\documentclass{aastex701}

\usepackage{amsmath}

\begin{document}

\title{Orbit-fitting for Directly-imaged Companions}

\author[0000-0002-3199-2888]{Sarah Blunt}
\affiliation{University of Colorado Boulder, Boulder, CO, USA}
\affiliation{University of California, Santa Cruz, Santa Cruz, CA, USA}
\email{sarah.blunt.3@gmail.com}

\submitjournal{PASP (invited tutorial)}

\begin{abstract}

The orbits of directly-imaged planets, brown dwarfs, and astrometric multiple stars are used to understand planet and star formation and dynamics, measure masses and interpret spectra, and more. In this paper, I review the field of orbit-fitting for directly-imaged companions. I begin by developing the standard Bayesian methodology for orbit-fitting, then proceed to discuss degeneracies and limitations of astrometric orbits, information gained by combining with other data types, and posterior sampling algorithms. I take a lengthy detour to theoretically motivate the Orbits for the Impatient (OFTI) algorithm for the first time, deriving useful tools for Gaia orbit-fitting in the process. Finally, I discuss non-Keplerian effects in detail, showing how non-Keplerian perturbations can be used to constrain dynamical masses and explaining the difference between the Jacobi/epicycle approximation and true N-body motion. Next, I discuss second-order perspective and light travel time effects that primarily impact nearby, fast-moving systems and wide binaries. Finally, I look to the future, previewing future instruments, missions, concepts, and data types that will keep astrometric orbit-fitters busy for years to come.

All code used to perform the analysis and make the plots shown in this paper will become available upon acceptance at https://github.com/sblunt/di-orbit-fitting-review and https://github.com/sblunt/oftei. 

\end{abstract}
\keywords{does anyone use these}

\section{Introduction} \label{sec:intro}

\subsection{Scope of this Review}

This paper reviews the field of orbit-fitting for companions (shorthand for planets, brown dwarfs, and binary star companions) directly imaged at high contrast. The techniques \citep{Follette:2023a} and general scientific value of high-contrast imaging \citep{Bowler:2016a, Currie:2023a} have been thoroughly covered elsewhere. This paper is primarily a tutorial (i.e. ``how'' to do orbit-fitting), but I will begin by motivating what we can learn from orbit-fitting. This introduction is intended to give a sense of the broad range of science that is enabled by orbit-fitting, but, of course, cannot cover every possible application.

The timing of this review, on the eve of Gaia's data release 4 (DR4), expected to have sensitivity to 8,000$\pm$ 2,000 exoplanets \citep{Lammers:2026a} is intentional. Although Gaia will discover planets using absolute astrometry timeseries (i.e. the position of a single object relative to a fixed reference frame over time), while direct-imaging orbit-fitting uses primarily relative astrometry (i.e. the position of one object relative to another object over time), much of the math and techniques between these two fields overlap. Lessons our community has learned about degeneracies, second-order effects, and biases should be collated before DR4; this review is my best attempt in this direction.

The remainder of this Section broadly describes the diverse science enabled by orbit-fitting of directly-imaged companions.

\subsection{Science Applications of Direct Imaging Orbit-fitting}

Companion eccentricities are expected to encode information about the formation and/or evolution of a planetary system. This is borne out in simulations; expectations for the population-level eccentricity distributions have been computed focusing on many distinct effects: formation via gravitational collapse in a circumstellar disk \citep{Schib:2025a}, planet-planet scattering (\citealt{Rasio:1996a}, \citealt{Chatterjee:2008a}, \citealt{Juric:2008a}, \citealt{Marleau:2019a}), secular interactions with outer planets or stellar companions (\citealt{Fabrycky:2007a}, \citealt{Naoz:2013a}), excitation due to stellar fly-bys \citep{DeRosa:2019a}, and planet-disk interactions (e.g. \citealt{Ragusa:2018a}). Individual studies of the allowed posterior eccentricities of a particular object can be used to constrain its formation pathways by comparing with simulations (\citealt{Blunt:2023a}, \citealt{DeRosa:2019a}), and population-level constraints can be used to understand the dominant mechanisms in subpopulations \citep{Bowler:2020a, Nagpal:2023a, DoO:2023a}. 

Obliquity and mutual inclination are additional dynamical tracers inferred from orbit-fits. Stellar obliquity, defined as the angle between a star's spin axis and a companion's orbital plane, planetary obliquity, defined as the angle between a \textit{planet's} spin axis and its orbital plane, and mutual inclination, defined as the angle between the orbital planes of two orbiting companions, are all defined using the orbital parameters $i$ and $\Omega$ (see Section \ref{sec:bayesian} for definitions of the orbital parameters). The angle between two angular momentum vectors is given by the spherical law of cosines (e.g. \citealt{Glebocki:1997a}):

\begin{equation}
    \cos{i_{\rm mut}} = \cos{i_b}\cos{i_c}+\sin{i_b}\sin{i_c}\cos{(\Omega_b -\Omega_c)}.
\end{equation} Relative astrometry alone constrains orbital inclination and $\Omega$ (to within a 180$^{\circ}$ degeneracy; see Section \ref{sec:degeneracies_omegas}). Therefore, the true 3D mutual inclinations between two directly-imaged planets can be constrained (e.g. HR 8799: \citealt{Wang:2018a}, Chavez et al in prep; $\beta$ Pic: \citealt{Lacour:2021a}, \citealt{Brandt:2021a}). In cases where an inner, non-imaged planet has a known orbital inclination (e.g. because it is transiting), mutual inclinations can also be calculated (\citealt{DeRosa:2020a}, \citealt{Xuan:2020a}, \citealt{Bardalez:2025a}). Stellar obliquities are slightly more complicated; we also need to constrain the star's inclination and $\Omega$. Stellar inclination can be measured by:

\begin{enumerate}
    \item modeling rotation-induced line broadening from high-resolution spectra, yielding a constraint on $v\sin{i}$ \citep{Gray:2005a}, and
    \item determining the stellar equatorial velocity by determining the stellar rotation period (commonly using photometric variability measurements) and the stellar radius (commonly using the Stefan-Boltzmann law; \citealt{Shajn:1929a}, \citealt{Bowler:2023a}).
\end{enumerate} In some cases, stellar inclinations can also be determined directly through asteroseismology (e.g. \citealt{Zhang:2021a}).

\cite{Bowler:2023a} performed this analysis at scale, demonstrating that stellar spin-planetary orbit misalignments are common. $\Omega_{*}$ is typically not known for stars, but can be measured in special cases for bright nearby stars with spectroastrometry (e.g. \citealt{Kraus:2020a}). Planetary obliquities are plagued by similar challenges; at the time of this writing, planetary spin axis inclinations have been determined using high-resolution spectroscopy (e.g. \citealt{Bryan:2020a}), but the $\Omega_{\rm p}$ values of these objects remain unknown. 

Parameters obtained from orbit-fitting can be used to study interactions between planets and circumstellar dust, gas, and comets. For example, the visible warp of the $\beta$ Pictoris debris disk \citep{Burrows:1995a} was long thought to be a signpost of excitation by an unseen inner planetary companion \citep{Mouillet:1997a}. Three planets have now been discovered in the system (\citealt{Lagrange:2010a}, \citealt{Lagrange:2019a}, \citealt{Nowak:2020a}, \citealt{Gibbs:2026a}), and the orbital parameters of planet b have been confirmed to enable excitation of the disk under some conditions \citep{Dawson:2011a}. Recent work with up-to-date orbital parameters of planets b and c reveals the warp cannot be maintained by a gaseous disk, placing constraints on the timescale of the emergence of the warp (i.e. it must have arisen after the gas dissipated; \citealt{Smallwood:2023a}, but note that this work has not, to my knowledge, been updated to include the newly discovered planet d). In the same stellar system, there are also variable spectroscopic signatures in the spectrum of the host star, which are interpreted as falling evaporating bodies or exocomets \citep{Ferlet:1987a}, \citep{Beust:1998a}. The orbital parameters of the gas giants in the system can be used to model the properties of these exocomets, including where in the circumstellar disk they originate from, and consequently what their likely composition is \citep{Beust:2024a}. Finally, mutual inclinations between circumplanetary disks and planetary orbits can be computed to learn about formation history \citep{Venkatesan:2025a}.

Although relative astrometry (or relative radial velocities) obtained through direct imaging cannot constrain a companion's mass (see Section \ref{sec:degeneracies_mass}), combining these measurements with other data types to measure dynamical (e.g. model-independent) masses is possible. Dynamical masses are important for directly-imaged planets because a) combined with independently measurable estimates of planetary age and effective temperature, they can constrain formation entropy, yielding insight about planet formation (e.g. \citealt{Marley:2007a}, \citealt{Thorngren:2016a}), and b) precise dynamical masses may be important for breaking degeneracies in atmosphere models of smaller imaged planets (see \citealt{Damiano:2025a} for an investigation in the context of future Earth-like planets imaged in reflected-light). Combining datasets for dynamical mass measurements has been successful in two major ways in the direct-imaging community. First, stars that show long-term (i.e. multi-year) trends in radial velocity (RV) are targeted for imaging, companions are discovered, and the relative astrometry from imaging and RVs are jointly modeled to constrain dynamical masses (e.g. \citealt{Crepp:2012a}). Second, stars that show long-term (i.e. multi-decade) accelerations in absolute astrometry are targeted for imaging, companions are discovered, and the absolute and relative astrometry are jointly modeled to constrain dynamical masses (e.g. AF Lep b \citealt{DeRosa:2023a}, \citealt{Mesa:2023a}, \citealt{Franson:2023a}). This second method has become a major industry for discovering new directly-imaged companions with the advent of catalogs computing astrometric accelerations using the Hipparcos and Gaia missions (\citealt{Snellen:2018a}, \citealt{Brandt:2018a}, \citealt{Kervella:2019a}; see \citealt{Brandt:2024a} for a review). It is worth emphasizing for our purposes in this article that although direct imaging often comes ``second,'' dynamical mass constraints are not possible without direct imaging (see Section \ref{sec:data_absastrom}).

Orbit-fitting is also often necessary to predict the location of a planet at a future observing epoch. Many modern spectroscopic instruments require coupling light from a planet directly into a single-mode fiber (e.g. VLTI/GRAVITY, \citealt{GRAVITY:2017a}; Keck/KPIC, \citealt{Delorme:2021a}) or slit (e.g. VLT/CRIRES+, \citealt{Dorn:2023a}) with a relatively small field of view, necessitating predictions of a directly-imaged planet's location. The process of predicting planets' future locations from orbit-fitting posteriors has become a routine part of observation planning \citep{Wang:2021a}. Future predictions are also important in individual interesting cases, such as the prediction of the transit of the Hill sphere of beta Pictoris b \citep{Wang:2016a}.

Orbit-fitting can also reveal and constrain deviations from two-body Keplerian motion due to interactions with other objects in the same system. This technique has been used to discover previously unknown candidates using relative astrometry alone (e.g. \citealt{Abuter:2024a}, which presents the discovery of a planetary-mass candidate from precise relative astrometric monitoring of an M-dwarf binary), and motivates the SHERA mission, which will use precise long-term relative astrometric monitoring of binary stars to search for exoplanet candidates in Keplerian residuals (\citealt{Bendek:2018a, Bendek:2023a}; Christiansen et al in prep). The Keplerian impact of one directly-imaged planet on another in the same system has been measured in specific systems; in particular, this effect was used to directly constrain the mass of $\beta$ Pictoris c using relative astrometry alone (\citealt{Lacour:2021a, Brandt:2021a}). This is discussed in  more detail in Section \ref{sec:nonkepler}. Deviations from two-body Keplerian motion could also be used to discover moons around directly imaged planets, and several such searches are underway (\citealt{Macias:2026a}).

In addition to moon searches using relative astrometry alone, it is also possible to search for moon signals in the RV timeseries of directly-imaged companions, following \cite{Vanderburg:2021a} (N.B. the RVs of the \textit{companion}, not the RVs of the primary star). \cite{Ruffio:2023a} showed that this technique is currently sensitive to smaller-mass moons than relative astrometry, even with ultra-precise astrometry. As more high-contrast, high-spectral resolution imaging instruments come online, these moon searchers are becoming a larger industry (e.g. \citealt{Horstman:2024a}).

The orbital posteriors can also be used to predict the long-term stability of systems, in particular by seeding N-body simulations and/or evaluating whether planets are in secular resonances (e.g. \citealt{Wang:2018a}). In addition, the orbital parameters of protoplanets still embedded in circumstellar disks can be used to study the ability of planets to open gaps in disks through comparison between observations and simulations \citep{Muley:2019a}.

\subsection{Outline of this Paper}

Section \ref{sec:bayesian} provides an overview of the process of Bayesian orbit-fitting, defines orbital parameters and coordinate systems, and discusses priors. Section \ref{sec:degeneracies} discusses several physical degeneracies inherent in astrometric orbit-fitting. Section \ref{sec:data} outlines how to jointly fit relative astrometry and other data types, specifically RVs and absolute astrometry. Section \ref{sec:fitting} goes over posterior fitting algorithms that are broadly used in this field, and goes on a somewhat extended but productive tangent in order to explain the Orbits for the Impatient \citep{Blunt:2017a} algorithm. Section \ref{sec:nonkepler} presents the theory behind measurements of non-Keplerian effects in directly-images systems, and Section \ref{sec:secondorder} discusses second-order effects that become important for nearby stars. Finally, in Section \ref{sec:concl}, I summarize, discuss near-future data, and conclude.

\section{Bayesian Orbit-fitting}
\label{sec:bayesian}

Orbit-fitting is the process of using data to make inferences about the orbit of a companion. \textit{Bayesian} orbit-fitting specifically aims to construct the posterior probability distribution over orbital parameters.

Why is it so common to perform \textit{Bayesian} orbit-fitting? Several papers have shown that the best-fit (defined either as the minimum $\chi^2$ orbit or the maximum a posteriori, or MAP, orbit) orbital parameters are often biased away from truth when the data cover a short fraction of the orbital arc (\citealt{Konopacky:2016a}, \citealt{Ferrer-Chavez:2021a}). In particular, \cite{Konopacky:2016a} identified that systematic biases in astrometry can yield preferences for very high eccentricities with times of periastron near the observation date. The bias of the MAP fit, assuming default priors, was also corroborated by \cite{Ferrer-Chavez:2021a}, especially for small amounts of orbital coverage. In general, astrometric posteriors for orbits with minimal data coverage are often multi-modal\footnote{In fact, astrometry-only orbits, even with perfect data and complete orbital coverage, are guaranteed to be multi-modal; see Section \ref{sec:degeneracies_omegas}.} and have very complex shapes (see Figures \ref{fig:orbit_frac_corner} and \ref{fig:ofti_oftEi}). Bayesian orbit-fitting allows you recover the suite of possible orbits, allowing a more accurate estimation of uncertainty in the orbital model.

In practice, systematic uncertainties, outliers, and underestimated errors yield biased posteriors, even with a Bayesian approach. Our field could certainly stand to develop more rigorous models of these processes, {\`a} la \cite{Hogg:2010a}.  

Let's now develop the classic Bayesian orbit-fitting model. We start by using Bayes' Theorem:

\begin{equation} \label{eq:posterior}
    p(\boldsymbol{\theta} | \{y_i\}_{i=1}^{N}) \propto p(\{y_i\}_{i=1}^{N} | \boldsymbol{\theta}) p(\boldsymbol{\theta}),
\end{equation} where $\boldsymbol{\theta}$ is an array of orbital parameters and $\{y_i\}_{i=1}^{N}$ is an array of N (potentially multi-dimensional) data points. The first term is the posterior, the second is the likelihood, and the third is the prior. We typically assume that data are uncorrelated in time\footnote{This is not a fundamental limitation. Lifting this assumption is equivalent to modeling the data with Gaussian process regression; see \cite{Aigrain:2023a}} and drawn from a Gaussian noise distribution, so that the likelihood is given by the Gaussian probability:

\begin{equation}
    p(\{y_i\}_{i=1}^{N} | \boldsymbol{\theta}) = \prod_{i=1}^{N}\frac{1}{(2\pi)^{\frac{d}{2}} C_i^{\frac{1}{2}}} \exp\left[-\frac{1}{2}(y_i - m_i(\boldsymbol{\theta}))^{T}C_i^{-1}(y_i - m_i(\boldsymbol{\theta}))\right],
\end{equation} where $m_i$ is an array of model predictions, $d$ is the dimensionality of the data points, and $C_i$ is the covariance matrix describing the observational uncertainty and covariance of the $i$th multi-dimensional measurement. To make this more concrete, let's assume we have five relative astrometric measurements, each with two dimensions: relative right ascension between host and companion ($\Delta \alpha$) and relative declination between host and companion ($\Delta \delta$). Let's further assume that all off-diagonal covariance matrix elements are 0; in other words, that $\Delta$RA and $\Delta$decl are not correlated in any of the measurements. This leaves us with:

\begin{equation} \label{eq:likelihood}
    p(\{\Delta \alpha_i, \Delta \delta_i\}_{i=1}^{5} | \boldsymbol{\theta}) = 
    \prod_{i=1}^{5} \frac{1}{\sigma_{\alpha, i} \sigma_{\delta, i} 2\pi}
    \exp{\left[-\frac{1}{2}\left(
    \frac{\Delta \alpha_i - m_{\alpha_i}(\boldsymbol{\theta})}{\sigma_{\alpha, i}}
    \right)^2\right]}
    \exp{\left[-\frac{1}{2}\left(
    \frac{\Delta \delta_i - m_{\delta_i}(\boldsymbol{\theta})}{\sigma_{\delta, i}}
    \right)^2\right]},
\end{equation} where $m_{\alpha_i}$ is our model prediction for the $i$th $\Delta \alpha$ measurement, and $\sigma_{\alpha, i}$ is that measurement's observational uncertainty. The quantities inside the exponentials may be recognized as $\chi^2$ values for each of the individual dimensions of the measurements. 

Let's next turn to defining our model. In this section, we will assume a purely Keplerian orbit (but see Section \ref{sec:nonkepler}). By solving the equations of motion for two bodies in space and projecting the resulting orbit on the plane of the sky (see \citealt{Murray:2010a} for the gory details), we obtain (following the conventions of \citealt{Green:1985a}):

\begin{equation}
\label{eq:radec}
\begin{split}
    \Delta \mathrm{RA} = \varpi a (1 - e \cos{\mathrm{E}}) \left[ \cos{^2\frac{i}{2}} \sin{(\nu + \omega_{\mathrm{p}} + \Omega)} - \sin{^2\frac{i}{2}} \sin{(\nu + \omega_{\mathrm{p}} - \Omega)}) \right] \\
    \Delta \mathrm{decl} = \varpi a (1 - e \cos{\mathrm{E}}) \left[ \cos{^2\frac{i}{2}} \cos{(\nu + \omega_{\mathrm{p}} + \Omega)} + \sin{^2\frac{i}{2}} \cos{(\nu + \omega_{\mathrm{p}} - \Omega)} \right]
\end{split}
\end{equation} where $a$, $e$, $\omega_{\mathrm{p}}$, $\Omega$, and $i$ are orbital parameters, and $\varpi$ is the system parallax. $\nu$ is the true anomaly, and E is the eccentric anomaly, which are related to elapsed time through the following definitions:

\begin{equation}
\label{eq:anomalies}
\begin{split} 
    M &= 2\pi \left(\frac{t - T_{\rm p}}{P}\right) \\
    \nu &= 2 \tan{^{-1} \left[\sqrt{\frac{1 + e}{1 - e}} \tan{\frac{E}{2}}\right]},\\
\end{split}
\end{equation} Kepler's equation:
\begin{equation} \label{eq:kep}
    M = \mathrm{E} - e\sin{\mathrm{E}},
\end{equation} and Kepler's third law:

\begin{equation}
    \left(\frac{P}{yr}\right)^2 = \left(\frac{a}{\rm au}\right)^3 \left(\frac{\rm M_{\odot}}{M_{\rm tot}}\right).
\end{equation}

Kepler's equation is transcendental and nonlinear, and must in general be solved numerically. A full review of the many methods that exist for solving Kepler's Equation is beyond the scope of this paper (indeed, entire books have been written on this topic). For the interested reader, the book \cite{Colwell:1993a} describes progress through the mid-1990s, and more recent papers (and references therein) have additional more modern ideas (\citealt{Lopez:2018a}, \citealt{Philcox:2021a}, \citealt{Zheng:2022a}, \citealt{Napier:2024a}). 

Altogether, this leaves us with a set of eight fitted parameters comprising $\boldsymbol{\theta}$:

\begin{itemize}
    \item $\varpi$: the system parallax. Parallax can often be constrained strongly with external measurements (e.g. from Gaia or Hipparcos; \citealt{GaiaCollaboration:2016a}, \citealt{Hipparcos:1997a}).
    \item $a$: the semimajor axis. $a$ is half of the longest diameter of the ellipse defining the companion's orbit, in physical units (e.g. au). The product $a\varpi$, therefore, gives the angular size of the orbit.
    \item $e$: the eccentricity, which sets the shape of the orbit.
    \item $\Omega$: the position angle of nodes (also called the longitude of the ascending node), which describes the orientation of the line of nodes. The line of nodes is the line of intersection between the orbit and the plane of the sky, defined to point toward the North Celestial Pole (NCP) for $\Omega$=0 in Equation \ref{eq:radec}.
    \item $i$: the orbital inclination, which describes the orbit's angle of rotation about its line of nodes. $i=0$ and $i=180^{\circ}$ are face-on orbits, and $i=90^{\circ}$ is an edge-on orbit in Equation \ref{eq:radec}. For $\omega_{\rm P}=\Omega=0$, increasing $i$ rotates the right half of the orbit toward the observer (assuming $\Delta$RA is decreasing to the right).
    \item $\omega_{\rm P}$: the argument of periastron (also called argument of periapsis). $\omega_{\rm P}$ describes the orientation of the orbit \textit{within the orbital plane}. In Equation \ref{eq:radec}, $\omega_{\rm P}=0$ means that the vector connecting the primary star with the companion's periastron is aligned with the NCP. Increasing $\omega_{\rm P}$ rotates this vector counter-clockwise (assuming $\Delta$RA is decreasing to the right).
    \item $T_{\rm p}$: epoch of periastron passage. This orbital parameter (appearing in equation \ref{eq:anomalies}) gives the time at which the companion passes through periastron. This parameter is not uniquely defined (e.g. both $T_{\rm p}$ and $T_{\rm p}$ + $P$, where $P$ is the orbital period, are equally valid), so it is often expressed as a fraction of the orbital period in order to ease posterior computation (see Section \ref{sec:fitting}). For example, following \cite{Blunt:2020a}, the fitted parameter is $\tau$, defined:
    \begin{equation} \label{eq:tau}
        \tau = \frac{T_{\rm P} - t_{\rm ref}}{P} \mod 1,
    \end{equation} where $t_{\rm ref}$ is a reference epoch chosen by the user. 
    \item $M_{\rm tot}$: the total mass of the system (primary mass + companion mass). 
\end{itemize}

In summary, $a$ and $e$ describe the size, shape, and relative time spent at each orbital position; $\tau$ defines the location of the companion at a given time; $P$ sets the time it takes for the companion to complete a full orbit (via $M_{\rm tot}$ and Kepler's Third Law, Equation \ref{eq:kep}); $i$ and $\Omega$ orient the orbital plane relative to the sky plane, and $\omega_{\rm P}$ orients the orbit within the orbital plane. 

\begin{figure}
    \centering
    \includegraphics[width=\textwidth]{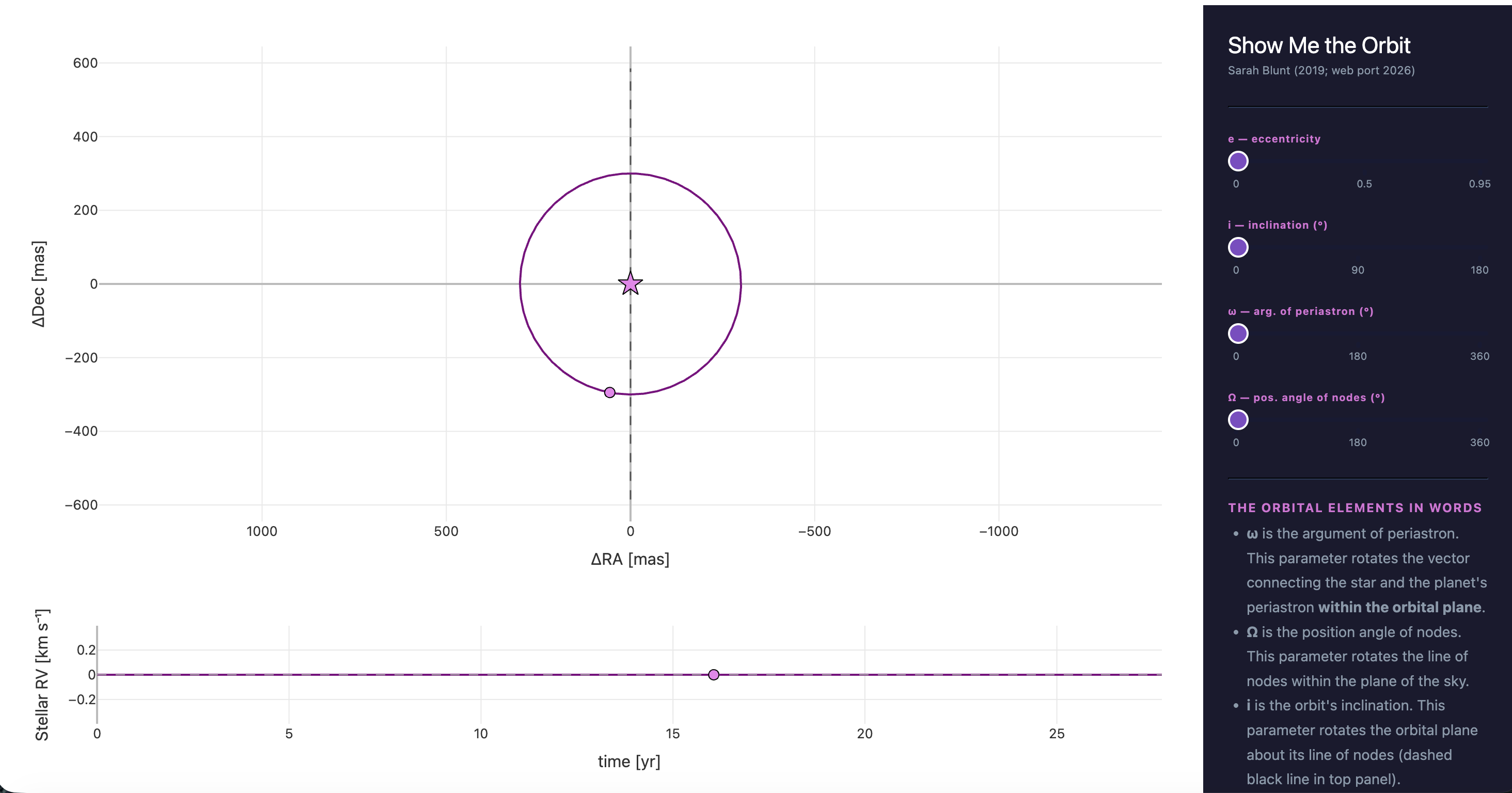}
    \caption{Screenshot from an interactive visualization of the orbital parameters, as defined in \texttt{orbitize!} (\citealt{Blunt:2020a}, \citealt{Blunt:2024a}). This figure is interactive in the open-access online version of this article, and can be accessed before the paper's acceptance at tinyurl.com/show-me-orbit.}
    \label{fig:show-me}
\end{figure}

Excellent static diagrams defining the orbital parameters with this set of conventions abound (see, e.g. \citealt{Fulton:2018a} Figure 1). In addition to these, Figure \ref{fig:show-me} shows an interactive visualization.

\subsection{Common Gotchas in Orbital Parameter Definitions}

Every two years or so, I become confused about conventions relating to the above definitions, particularly about ``the angles'' ($i$, $\omega_{\rm p}$, and $\Omega$), and need to write yet another unit test to convince myself I have defined them correctly in my own codes. Why are these definitions so confusing? The main reason is that different communities and pieces of software use different conventions. Some common ``gotchas'' include: 

\begin{enumerate}
    \item $i$ is defined differently for exoplanet and binary star orbits than it is for solar system orbits. In the solar system, $i=0$ is commonly defined to be within the plane of the solar system, which appears edge-on from the perspective of an observer within the solar system. For exoplanets, following Equation \ref{eq:radec}, $i=0$ is face-on!
    \item Conventions differ for $\omega_{\rm p}$ as well. In many software packages designed to fit stellar RV data (e.g. \texttt{radvel}; \citealt{Fulton:2018a}), the argument of periastron is defined for the orbit of the \textit{primary} around the system's barycenter, whereas in Equation \ref{eq:radec}, it is defined for the orbit of the \textit{companion}. These two definitions are offset from one another by 180$^{\circ}$. When translating results between two orbit-fitting codes, it is important to affirm which  definition is being used. In this article, I use $\omega_{\rm p}$, rather than $\omega$, to emphasize that this parameter describes the orientation of periastron location of the \textit{companion (planet)}.
    \item RV (which I will add to the model in Section \ref{sec:data_rvs}) is sometimes defined to be positive when the object in question is moving \textit{away} from the observer (this is most common), and sometimes defined to be positive when the object is moving \textit{toward} the observer (this is less common, but does happen). Again, it is important to compare coordinate systems when comparing results from different codes. 
    \item When comparing fits using the $\tau$ definition of the epoch of periastron passage (Equation \ref{eq:tau}), check that both fits use the same definition of $t_{\rm ref}$.
\end{enumerate}

\subsection{Typical Priors}
\label{sec:typical_priors}

So far, we have defined our model (Equation \ref{eq:radec}) and likelihood (Equation \ref{eq:likelihood}). In order to calculate our posterior (Equation \ref{eq:posterior}), we also need to define a prior. The ``best'' prior for astrometric orbit fitting is an active area of research (see, e.g. \citealt{ONeil:2019a}. However, it is worth spending some time briefly motivating the ``typical'' prior. In this case, the prior is assumed to be separable; meaning:

\begin{equation} \label{eq:prior}
    p(\boldsymbol{\theta}) = p(a)p(e)p(i)p(\omega_{\rm p})p(\Omega)p(\tau)p(\varpi)p(M_{\rm tot}).
\end{equation} Each of these distributions is often assumed to be uninformative (except when external information can be used to inform the fit, for example literature inferences about $\varpi$ and $M_{\rm tot}$), which literature papers often translate to mean uniform (for bounded parameters like $\tau$ and $\omega_{\rm p}$) or log-uniform (for positive unbounded parameters like $a$) probability distributions\footnote{``Uninformative prior'' is an  imprecise concept in Bayesian statistics. It can be made more precise by calculating, e.g. the maximum entropy distribution for a parameter.}. 

\begin{figure}
    \centering
    \includegraphics[width=\linewidth, trim = {.5in 1.5in 4in 0}]{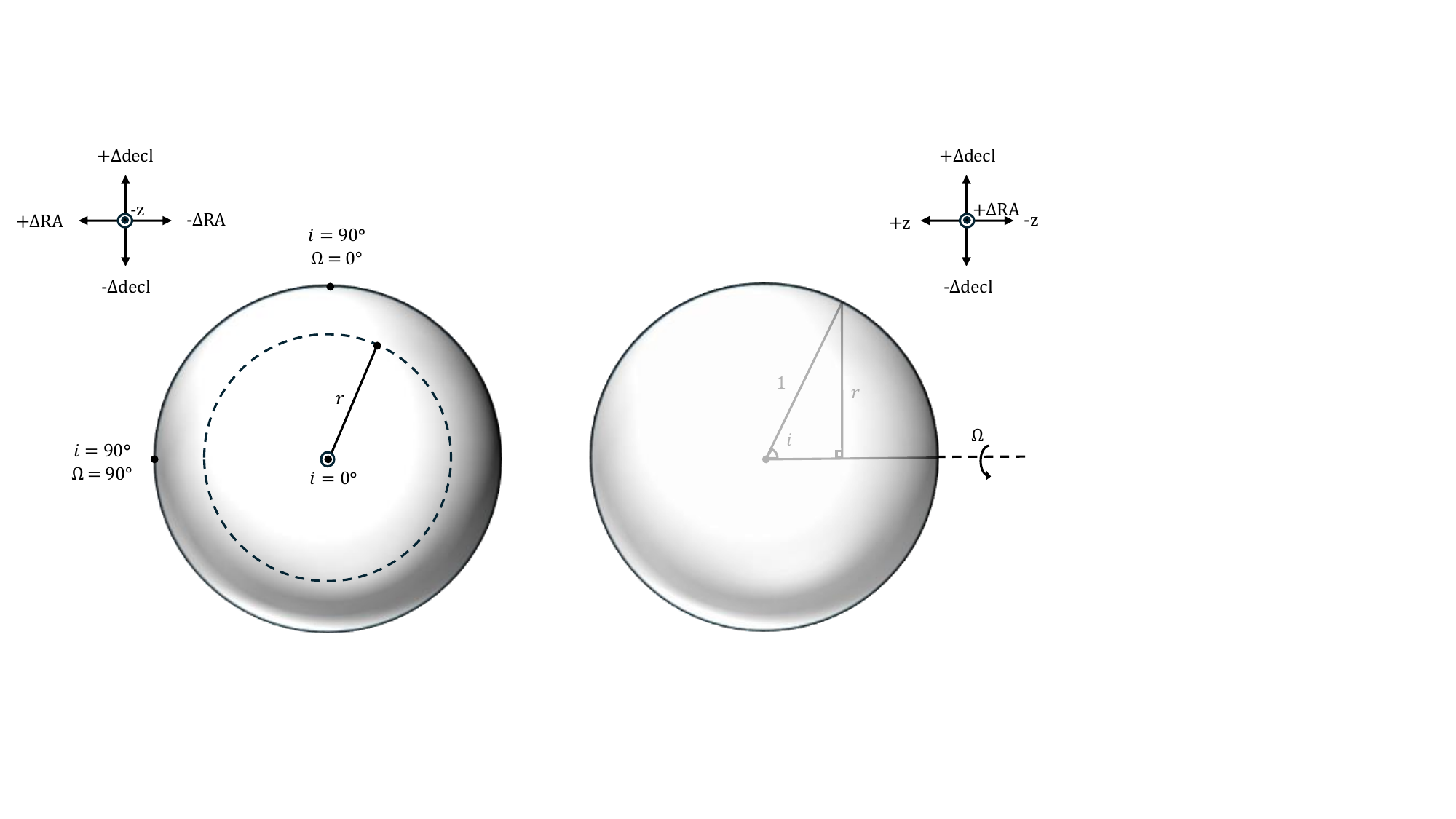}
    \caption{Geometry useful to explain the origin of the $p(i)p(\Omega)\propto\sin{i}$ prior (see Section \ref{sec:typical_priors}). }
    \label{fig:inc_prior}
\end{figure}

The major important exception is the prior on $\Omega$ and $i$, which can be non-intuitive. Recall that together, $\Omega$ and $i$ define the orientation of the plane of the orbit. Our uninformative prior should show no preference for any particular orientation. It turns out that a uniform prior on $i$ translates to an overdensity of edge-on orbits, and the correct prior is $p(i) \propto \sin{i}$. You can prove this many different ways, but my favorite method uses geometric reasoning. I'll use Figure \ref{fig:inc_prior} to assist here. First, notice that the orientation of the orbital plane can be described by the orientation of a unit vector normal to the plane. The left panel of Figure \ref{fig:inc_prior} shows the intersections of the normal vector and the unit sphere for a few combinations of $i$ and $\Omega$. Next, notice that for a given value of inclination $i$, more ``real estate'' on the unit sphere surface is covered for values of $i$ closer to 90$^{\circ}$ than closer to 0, and the amount of real estate covered by an arbitrary inclination $i$ is equal to the circumference of the circle subtended by the vector when increasing $\Omega$ from 0$^{\circ}$ to 360$^{\circ}$. What's the circumference of that circle? The right panel of Figure \ref{fig:inc_prior} rotates the unit sphere to the right by 90$^{\circ}$ in order to help us figure this out. The radius of the circle is, in fact, $\sin{i}$. For $i=90^{\circ}$, the circle circumference is 2$\pi$, so points on the unit sphere with inclination $i$ take up $\sin{i}$ times less real estate than points with inclination $i=90^{\circ}$. This is a problem, because if we set a uniform prior on inclination, orbits that take up less real estate will be more likely to be randomly selected.\footnote{This becomes clear when thinking about the case of $i=0^{\circ}$. In this case, every value of $\Omega$ yields the same point on the unit sphere, so this unit sphere point is more likely to be drawn than the point at $i=90^{\circ}$, $\Omega=90^{\circ}$.}. Fortunately, we've just figured out how to fix this; we just have to make sure that orbits with inclination $i$ are drawn $\sin{i}$ times as often as orbits with inclination $0^{\circ}$; in other words, $p(i)p(\Omega) \propto \sin{i}$. For another helpful visualization, see the \texttt{orbitize!} documentation.\footnote{\href{https://orbitize.readthedocs.io/en/latest/faq/Orientation_Of_Orbit.html}{orbitize.readthedocs.io/en/latest/faq/Orientation\_Of\_Orbit.html}}

\subsection{What about Hyperbolic Orbits?}

A common question I am asked about orbit-fitting is ``why do you assume e$<$1?'' In the context of the above formalism, this is a prior assumption. However, it is well founded. 

Upon discovery of a new directly-imaged planet, exoplaneteers often 1) demonstrate that the object has common proper motion with the host star (e.g. \citealt{DeRosa:2015a}, \citealt{backtracks_code}), and 2) identify a spectral type. Given that the planet and host star are moving in the same direction, for short orbital arcs, there are sometimes hyperbolic solutions with nonzero likelihoods. Why do we rule these out?

Assuming that a planet is on a hyperbolic orbit is the same as assuming a chance alignment between the host star and the putative companion. The section ``Calculation of background T dwarf contamination rates'' in the Supplementary Material of \cite{Macintosh:2015a} outlines the calculation of the probability of a chance alignment very clearly. Briefly, one can take the known luminosity function (i.e. number of objects per volume of space) of objects with the spectral type of the companion from wide-field surveys, integrate this out to a distance where the object would not be detectable by the instrument, and calculate the probability of observing it in the field of view (FOV) of the instrument. In \cite{Macintosh:2015a}, the authors perform this calculation for the (then) newly-discovered planet 51 Eridani b, finding that across a survey of 44 stars, the chance of observing an unbound object in their FOV with the spectral type of 51 Eridani b is $\sim$1e-6. Once the planet was demonstrated to have common proper motion with the host star \citep{DeRosa:2015a}, the chance alignment probability was reduced so much that the common proper motion was taken as proof that the companion was bound. 

Putting on a more Bayesian hat, we can re-frame the above argument as: the probability of observing a planet with the given spectral type exactly at the moment when it is near the periastron of its hyperbolic orbit is so low, relative to the occurrence rate of bound planets\footnote{Technically this is a little circular, since the occurrence rates of directly imaged planets (e.g. \citealt{Nielsen:2019a}) are inferred assuming observed planets are indeed bound.}, that we can effectively assume a prior probability of 0 for e$>$1. 

\section{Degeneracies \& Limitations}
\label{sec:degeneracies}

Not every directly-imaged companion has a known orbit, and even those that do are limited by degeneracies induced by observational baseline and/or fundamental parameter degeneracies (to say nothing of systematic errors in data). In this section, I discuss physical degeneracies inherent in the astrometric orbit-fitting problem. By ``physical degeneracies,'' I mean \textit{uncertainties in our derived parameters that are not a function of how ``good'' the data are}. In other words, even having perfect data would not resolve a physical degeneracy\footnote{I am being slightly cagey here, because some of the degeneracies I discuss in this section do depend on the observing baseline, so they are a function of the length of time one is observing for, even if they are not a function of the uncertainties on the individual data points.}. 

First, it is not possible to constrain an orbit for every directly-imaged companion because not all companions have measured orbital motion. Figure 11 from \cite{Bowler:2020a} makes this point well. At large separations from their primaries ($>>$100 au for exoplanets orbiting solar-type stars), companion orbital motion cannot be detected with relative astrometry, and orbital parameters like eccentricity and inclination, which strongly depend on the observed rate of orbital motion over time, are unconstrained\footnote{This does \textit{not} mean it is impossible to compute an orbital posterior for these objects, but it does mean that the marginalized posterior over eccentricity will be exactly the prior.}. For widely-separated ($>>$100 au) binary star systems where both components of the system are resolved (e.g. by Gaia), differences in measured proper motion, potentially combined with differences in parallax and/or absolute radial velocity, can be interpreted as orbital motion, and a posterior over orbital properties can be computed using these differential measurements. This is the approach used in \cite{Pearce:2020a}. As an aside, when relative position and motion in all six dimensions is constrained (i.e. one has measurements of parallax, radial velocity, position in RA and decl, and proper motion in RA and decl for both components of a binary), orbit-fitting, as outlined in the previous section, becomes unnecessary, and one can compute a posterior through coordinate transformation alone (see \citealt{Blunt:2019a} Section 5.2.1, as well as \citealt{Venner:2022a}).

\begin{figure}
    \centering
    \includegraphics[width=\linewidth]{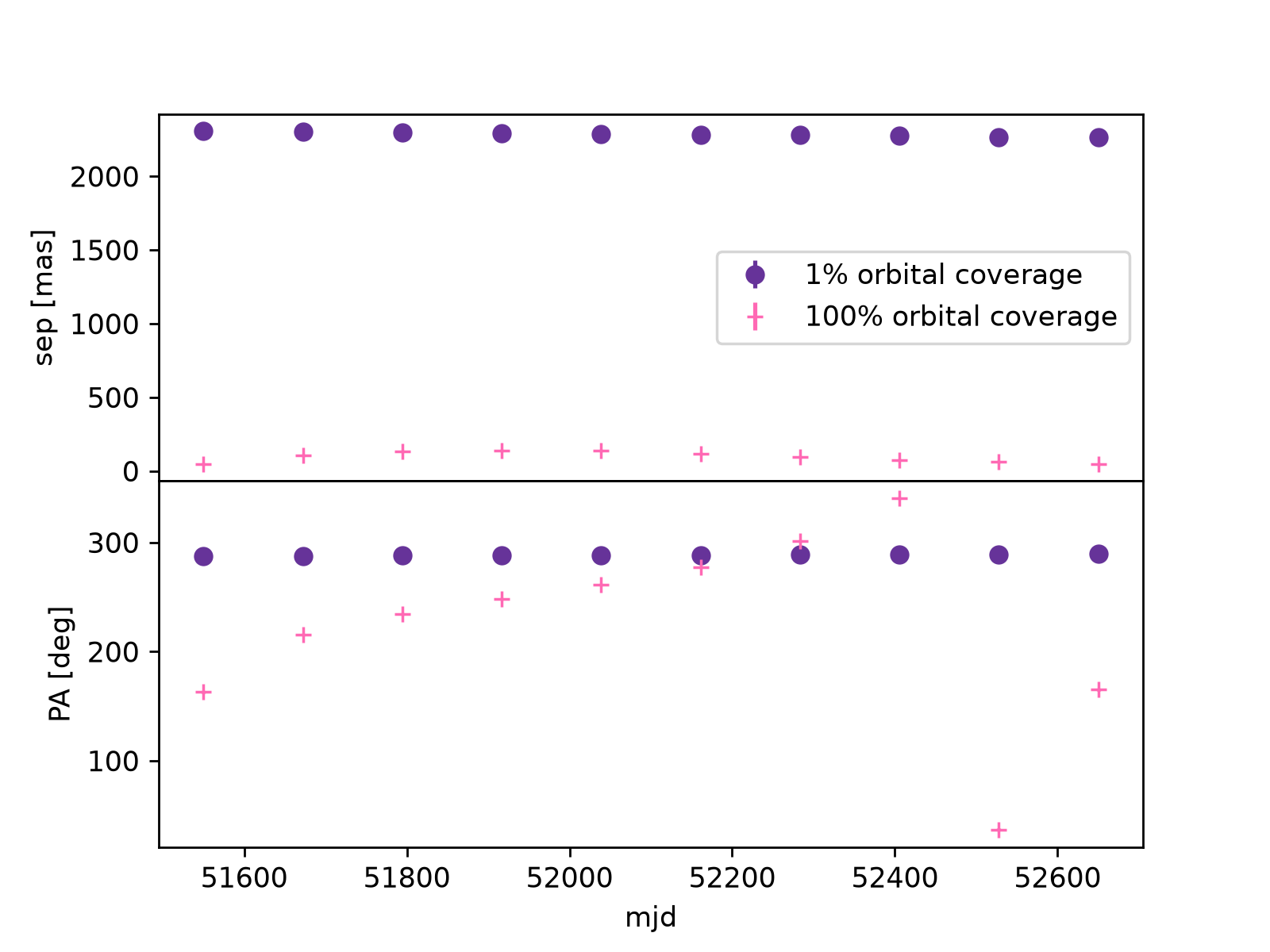}
    \caption{Simulated datasets used to generate the posteriors shown in Figure \ref{fig:orbit_frac_corner}. I focus on two illustrative cases: linear orbit motion (1\% orbital coverage, in this case) and complete orbital coverage. In order to generate these data, I assumed: M$_{\rm tot}$=M$_{\odot}$, $e=0.5$, $i=45^{\circ}$, $\omega_P=45^{\circ}$, $\Omega=45^{\circ}$, $\tau_{58849}=0.8$, and $\varpi=50$mas. For each desired orbit coverage fraction, I calculated the appropriate orbital period, assuming a constant observing baseline of 1,100 days, and calculated the semimajor axis from Kepler's third law. I assumed 1 mas uncertainties in RA and decl for all data points, and added random Gaussian noise. Simulated datasets are shown in polar coordinates. }
    \label{fig:orbit_frac}
\end{figure}

\begin{figure}
    \centering
    \includegraphics[width=\linewidth]{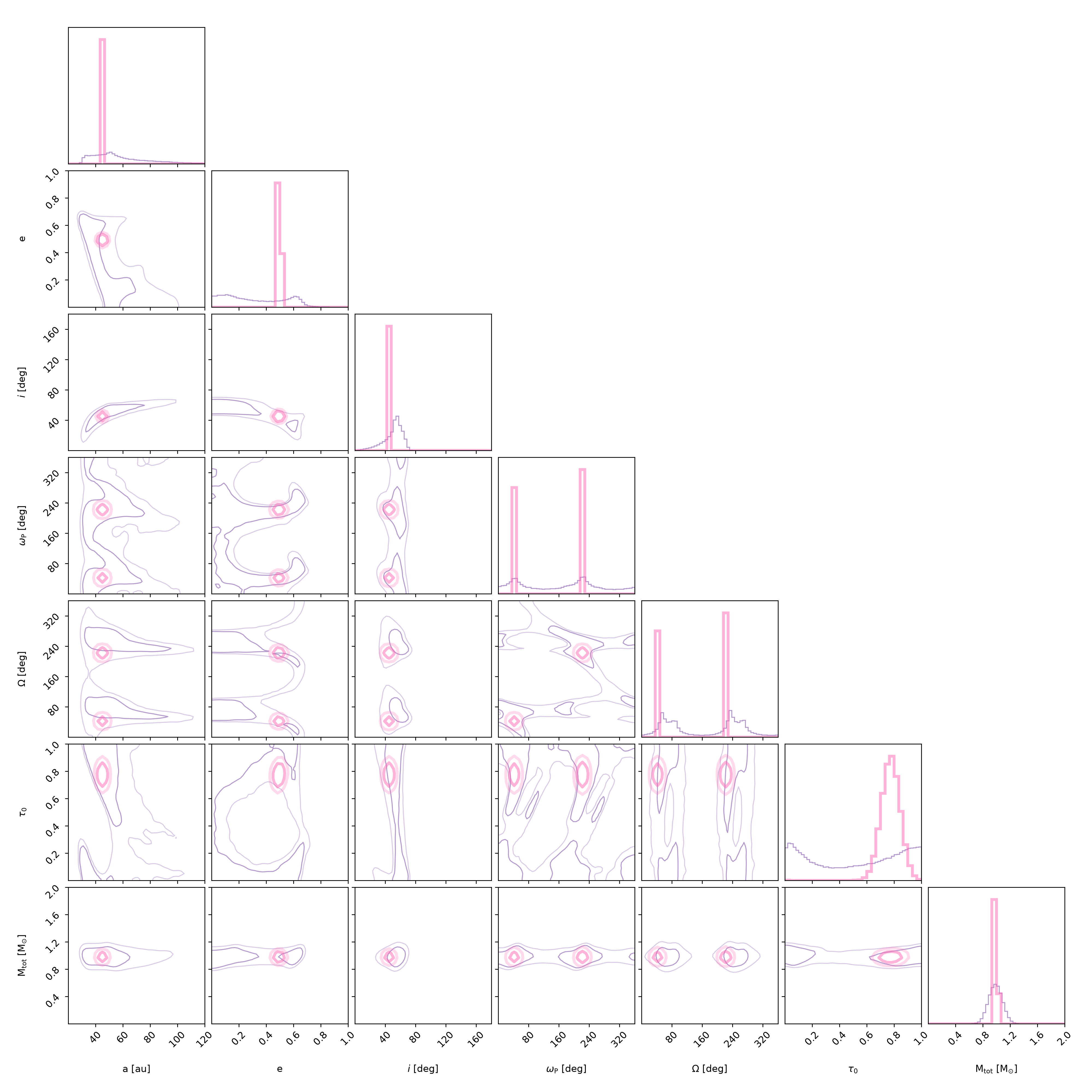}
    \caption{Orbital posteriors for each of the simulated datasets shown in Figure \ref{fig:orbit_frac}. Diagonal panels show marginalized one-dimensional posterior, and off-diagonal panels show two-dimensional covariances between fitted parameters. Slightly unequal peak heights in $\Omega$ and $\omega_P$ are due to imperfect convergence; they should be exactly the same height. Only 50\% and 80\% contours are shown for visual clarity, and the 1\% case uses fewer bins to make the marginalized 1D probabilities (diagonal panels) easier to visually compare. Thin purple lines correspond to the linear orbital motion case, while thick pink lines correspond to the complete orbital coverage case. These posteriors were computed using the OFTeI algorithm (Section \ref{sec:oftei}) as implemented in \texttt{orbitize} v4. I used 20 temperatures, 1,000 walkers, and 30,000 total steps, the first 10,000 of which were discarded as burn-in. These hyperparameters are likely overkill; an exploration of hyperparameter space using OFTeI in \texttt{orbitize!} v$\geq4$ will be presented in Dror et al. (in prep). I applied a log-uniform prior on semimajor axis bounded between 0.1 au and 500 au, default priors on $e$, $i$, $\omega_{\rm P}$, $\Omega$, and $\tau$, and a log-uniform prior on period bounded between (0.1$^3$)$^{1/2}$ years and (500$^3$)$^{1/2}$. I also applied a Gaussian prior on total mass, as discussed in the caption of Figure \ref{fig:ofti_oftEi}. Parallax was fixed at the true generated value. The generated datasets had very different true semimajor axis values, so I multiplied the shorter orbital period semimajor axis posteriors by the ratio of the generated semimajor axes to facilitate comparison. Takeaway: in general, as orbital coverage increases, the posteriors become more constrained. A strong eccentricity-inclination degeneracy (Section \ref{sec:ecc_inc}) is visible for the linear orbital motion case.}
    \label{fig:orbit_frac_corner}
\end{figure}

In order to introduce some of the degeneracies discussed in the subsections below, I show in Figures \ref{fig:orbit_frac} and \ref{fig:orbit_frac_corner} the impact on posteriors of astrometric observations covering different fractions of the orbital period. Two important regimes are highlighted: 1) linear orbit motion, where no acceleration in orbital position over time is apparent and 2) complete coverage, where the data span the entire orbital period. There are, of course, many subtleties here: the amount of orbital information possible to obtain from data depends strongly on eccentricity, for example (e.g. \citealt{Blunt:2019a}), so these plots should be used just for intuition building.

\subsection{Total Mass}
\label{sec:degeneracies_mass}

From scrutinizing Equations \ref{eq:radec} and \ref{eq:kep}, it is apparent that \textit{companion mass} does not have any impact on observed relative astrometry; only the total system mass (via Kepler's third law, Equation \ref{eq:kep}) directly affects the observables. This means that \textit{in general, we cannot constrain dynamical masses from relative astrometry alone} (but see Section \ref{sec:epicycle}). That said, if the mass of the planet can be safely assumed to be negligible compared to the mass of the star, then the total mass derived from Keplerian analysis can be treated as a constraint on the dynamical mass of the primary. In practice, the reverse logic is often employed: an independent constraint on the mass of the primary (from e.g., spectroscopic analysis) is used as a prior on the total mass when the planet mass is small and can be ignored. Stellar mass estimation is a field in and of itself, so I will content myself here by noting that stellar masses are generally well calibrated from spectral characteristics for solar-like stars, and less so for stars farther from solar (see, e.g. \citealt{Mann:2015a}), and that statistical uncertainties on stellar masses inferred from individual stellar model grids are generally much smaller than systematic uncertainties inferred from determinations using several model grids. \cite{Tayar:2022a} outlines a systematic approach to estimating systematic uncertainty floors inherent from combining multiple grid-based mass estimates. I will also caution the reader to remember, in cases where the companion mass is not negligible with respect to the primary mass, to propagate uncertainties from both primary and secondary mass estimates in determining the prior distribution on M$_{\rm tot}$. Finally, I caution the reader that stellar mass estimates can be wrong if there are in fact more bodies in the system than originally thought (e.g. \citealt{Xuan:2024a}). 

\subsection{Parallax and Semimajor Axis}

A second important degeneracy is between semimajor axis ($a$), total mass (M$_{\rm tot}$), and parallax ($\varpi$). If we just had relative astrometric measurements and no external knowledge of the system parallax, we would not be able to distinguish between a system that has larger distance and larger semimajor axis (and therefore larger total mass, assuming a fixed period) from a system that has smaller distance, smaller semimajor axis, and smaller total mass. Luckily, we live in an era where parallax measurements for planet-hosting stars are generally excellent overall thanks to the Gaia mission \citep{GaiaCollaboration:2016a}, and strict priors can often be applied to parallax, breaking the degeneracy and enabling dynamical mass measurements of stars (when planet mass is negligible). However, this degeneracy is important to understand when considering the impact of potential biases in parallax or stellar mass measurements. In addition, Gaia parallaxes are not always available (especially for very bright or very faint stars; see \cite{MacLeod:2025a} for a consequential example where parallax is not measured by Gaia). Gaia parallaxes are also not infallible or prior-independent; see \cite{Bailer-Jones:2015a}. 

\subsection{$\Omega$ and $\omega_{\mathrm{P}}$}
\label{sec:degeneracies_omegas}

\begin{figure}
    \centering
    \includegraphics[width=\linewidth]{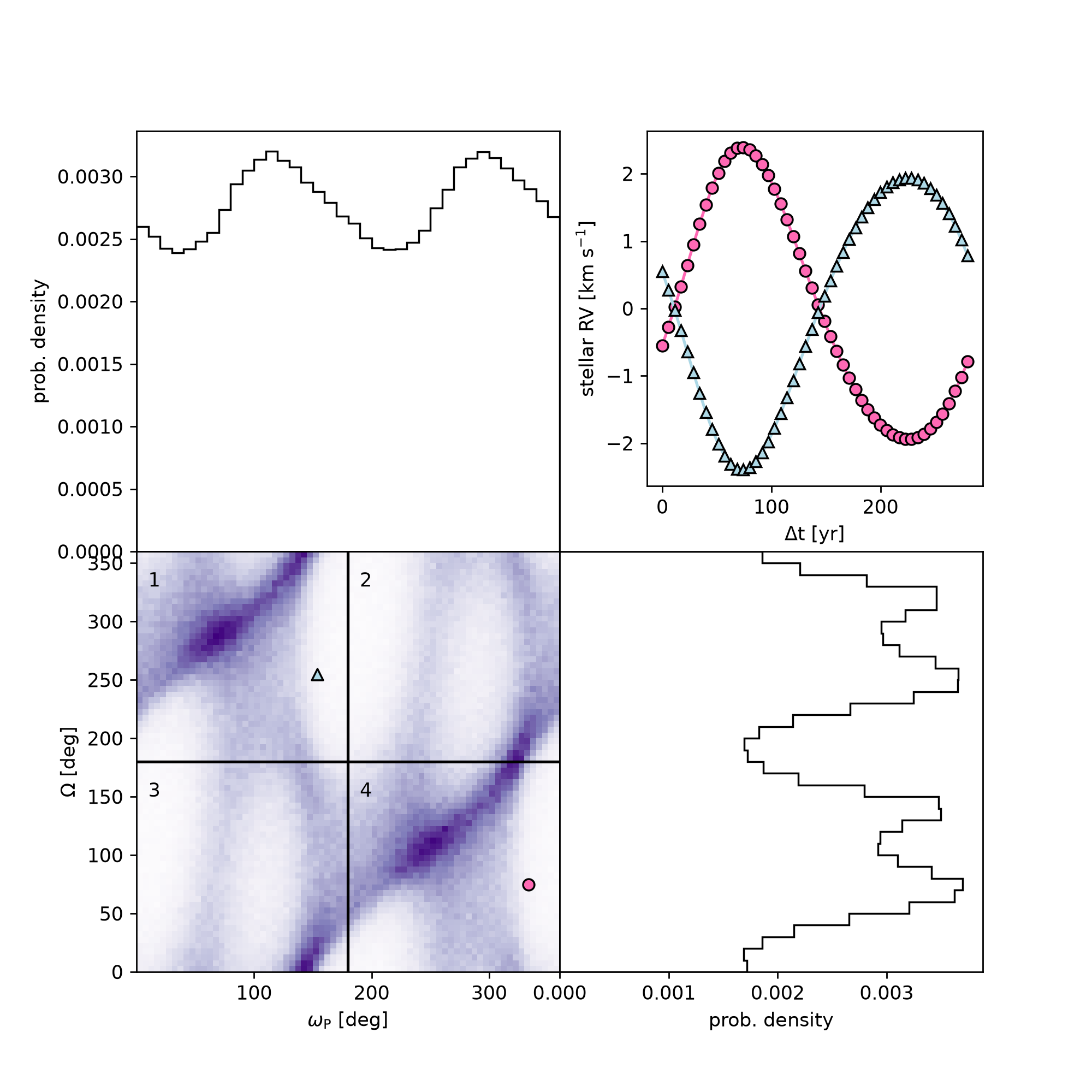}
    \caption{The astrometric $\Omega$-$\omega_{\rm P}$ degeneracy, reproduced for the GJ 504 b dataset presented in the \texttt{orbitize!} quickstart tutorial using the OFTI algorithm\footnote{\href{https://github.com/sblunt/orbitize/blob/main/docs/tutorials/Quick-Start.ipynb}{https://github.com/sblunt/orbitize/blob/main/docs/tutorials/Quick-Start.ipynb}}. OFTI was run until 1e6 orbits were accepted. As explained in the text, marginalized posteriors over $\Omega$ and $\omega_{\rm P}$ have a characteristic ``double-peaked'' structure. Top left: marginalized 1D posterior over $\omega_{\rm P}$, showing two symmetric peaks. Bottom left: same, for $\Omega$. Bottom left: 2D covariance between the two parameters. Quadrants 1 and 4 are, as required by Equation \ref{eq:omega-omega}, identical, as are quadrants 2 and 3. Any small differences are due to random sampling errors. The pink circle and blue triangle indicate points in parameter space that have identical posterior density, according to Equation \ref{eq:omega-omega}. Top right: the stellar radial velocity curves of the points in parameter space indicated in the bottom left panel (with otherwise identical orbital parameters). Although astrometry alone cannot (with any amount or quality of data) distinguish between these, they correspond to physical differences in the orientation of the orbit, distinguishable with RV measurements.}
    \label{fig:omega-Omega}
\end{figure}

Equation \ref{eq:radec} is invariant to the transformation:

\begin{equation} \label{eq:omega-omega}
\begin{split}
    \omega_{\rm P}^{'} &= \omega_{\rm P} + \pi \\
    \Omega^{'} &= \Omega + \pi
\end{split}
\end{equation} which creates a 180$^{\circ}$ degeneracy between particular (physically distinct!) values of $\omega_{\rm P}$ and $\Omega$, and a characteristic ``double-peaked'' structure in marginalized 1D posteriors over these parameters (see Figure \ref{fig:omega-Omega}). Physically, this degeneracy comes about because relative astrometry alone only constrains motion in the plane of the sky; an orbit tilted toward the observer, with the planet moving away from the observer, has the same projection on the sky as an orbit tilted away from the observer, with the planet moving toward the observer. This degeneracy can be broken by radial velocity measurements (either of the star or of the planet), as Figure \ref{fig:omega-Omega} shows. 

This ``omega/Omega'' degeneracy can either be helpful or harmful, depending on your goals. It can be \textit{harmful} because many MCMC algorithms struggle to converge when the posterior is multi-modal or otherwise significantly non-Gaussian. For this reason, many software packages include an option to restrict the $\Omega$ (or $\omega_{\rm P}$; it makes no difference) prior between 0-180$^{\circ}$. However, the degeneracy can also be a \textit{helpful} tool in assessing MCMC convergence for the same reason; if the $\Omega$/$\omega_{\rm P}$ peaks appear symmetric, it is a good indication that your MCMC has converged. Anecdotally, I have found this to be a much more reliable metric of convergence than many more commonly used convergence metrics for astrometry-only orbit fits. 

\subsection{Eccentricity-Inclination-Semimajor Axis for Incomplete Orbits}
\label{sec:ecc_inc}

\begin{figure}
    \centering
    \includegraphics[width=\linewidth]{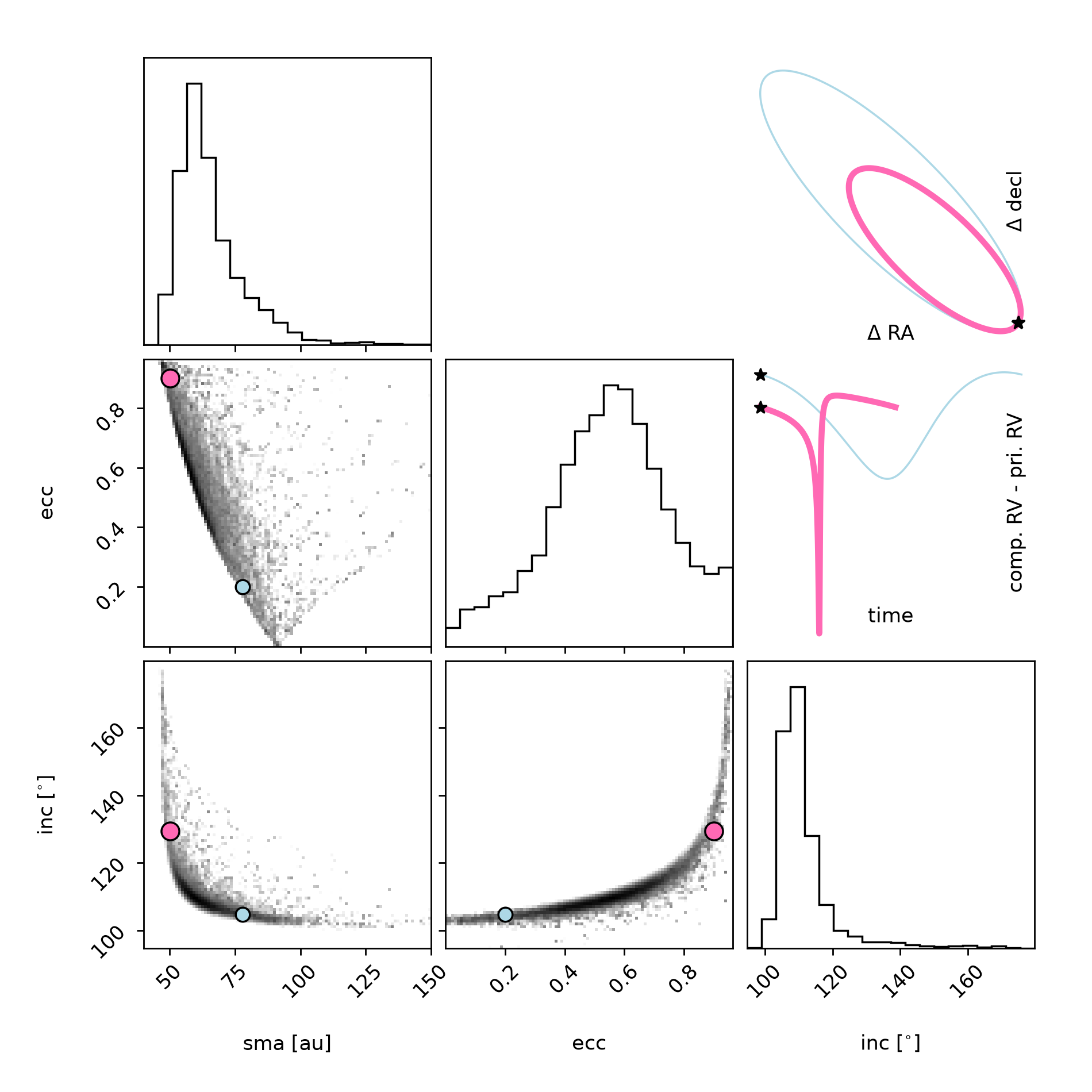}
    \caption{Visualization of the eccentricity-inclination-semimajor axis degeneracy. Diagonal panels show 1D marginalized posteriors, and panels below the diagonal show 2D covariances between posterior parameters. For clarity, I used a logarithmic density scale. The orbit shown is that of HIP 65426 b, fitted to relative astrometry, as presented in \citealt{Blunt:2023a}. Two particular posterior samples are labeled: a high-eccentricity sample (large pink point), and a low-eccentricity sample (small blue point). In the top right panel, the projections of these orbits in the plane of the sky are shown, and immediately below, the relative radial velocity curves (difference between companion RV and primary RV) vs time are shown. In both, the thick pink line corresponds to the high eccentricity orbit, and the thin blue line corresponds to the low eccentricity orbit. The epochs where data have been taken are indicated by black stars (although the data cover several years, this orbit is so long that these multiple epochs appear as one point). Takeaway: when astrometric orbital motion is linear, orbital posteriors display strong, banana-shaped covariances between semimajor axis, eccentricity, and inclination. It is possible to reduce the degeneracy by either waiting to observe orbital acceleration (which is often infeasible due to long orbital periods) and/or measuring the planetary radial velocity. }
    \label{fig:ecc-inc-sma}
\end{figure}

Incomplete astrometric orbits often show strong, banana-shaped covariances between eccentricity, inclination, and semimajor axis (\citealt{Ferrer-Chavez:2021a}; Figure \ref{fig:ecc-inc-sma}). Let's use HIP 65426 b \cite{Blunt:2023a} as an example to understand this degeneracy. Directly-imaged planets at large separations from their primary stars often show only linear orbital motion. This can be explained by two equally likely\footnote{I am using ``likely'' in the sense of ``likelihood'' here; i.e. not distinguishable from the data alone.} scenarios: 1) the orbit is not accelerating (or really that the rate of orbital acceleration is undetectable given the measurement uncertainties), or 2) the orbit is accelerating rapidly, but all of the acceleration is happening in the radial direction. Scenario 2 requires the planet to be close to edge-on, be currently close to periastron and have a semimajor axis much larger than its current orbital separation\footnote{Note that opposite covariances are also possible depending on what part of the orbit is well-sampled; see \citealt{Blunt:2019a} for a counterexample using RV data}. This (perhaps un-physical) preference for orbital posteriors of directly-imaged planets to be near periastron is discussed in \cite{Konopacky:2016a}. 

How can this degeneracy be broken? There are two general paths forward. Path 1 involves waiting until more of the orbit has been observed with astrometry (in the community, people often talk about wanting to detect ``orbital curvature'' or acceleration in the sky plane). This works because of the strong covariance with semimajor axis; the predicted angular size of the orbit decreases with increasing eccentricity, so as the actual size of the orbit becomes apparent, the posterior covariance is slowly chipped away until the true eccentricity (and semimajor axis and inclination) are constrained. This is a serious problem for many directly-imaged planets, however, which have predicted orbital periods of hundreds or even thousands of years (e.g. \citealt{Bowler:2020a}). An alternative approach that has been gaining traction over the past few years is to measure the radial velocity of the planet itself (relative to the star; see Section \ref{sec:data_rvs}), using high-resolution, high-contrast instruments (e.g. CRIRES+; \citealt{Follert:2014a}). Measuring the radial velocity constrains the motion in the z-direction, reducing the degeneracy (e.g. \citealt{Roberts:2025a}, \citealt{Venkatesan:2025a}). Venkatesan et al. (in prep) explores in detail the capacity of relative RVs to break this degeneracy and pinpoint the eccentricities of long-period exoplanets. 

\section{Combining Imaging and Other Data Types}
\label{sec:data}

\subsection{Stellar RVs}
\label{sec:data_rvs}

In the \texttt{orbitize!} coordinate system, and relative to the system barycenter, the radial velocity\footnote{Note that \texttt{orbitize!} defines positive RV to mean moving away from the observer; see Figure \ref{fig:show-me}.} of the \textit{planet} due to the gravitational influence of the star is:

\begin{equation}
    rv_p(f) = M_* \sin i\sqrt{\frac{G}{a (1-e^2)M_{\rm tot}}}  (\cos (\omega_p+\nu)+e \cos \omega_p),
\end{equation} and the radial velocity of the \textit{star} due to the gravitational influence of the planet is:

\begin{equation}
    rv_*(f) = M_p \sin i \sqrt{\frac{G}{a (1-e^2)M_{\rm tot}}}   (\cos (\omega_*+\nu)+e \cos \omega_*),
\end{equation} where $\omega_*$ is the argument of periastron of the star's orbit, which is equal to $\omega_p$ + 180$^{\circ}$. Performing a ``joint fit'' incorporating both RV measurements and relative astrometric measurements is done by constructing a Gaussian likelihood analogous to Equation \ref{eq:likelihood}, then multiplying the RV- and relative astrometric likelihoods\footnote{Beware, however, that this assumes the RV and astrometric datasets are uncorrelated. See \cite{Blunt:2023b} Section 4.1.}.

In these equations, the individual component masses M$_p$ and M$_*$ enter. This means that adding radial velocity timeseries to a relative astrometry only model breaks the total mass degeneracy (Section \ref{sec:degeneracies_mass}) and enables measurements of individual component masses (``dynamical'' masses). However, in direct imaging, often the measurable is a \textit{relative} RV measurement, because calibrating the RV zero-point of a high spectral resolution instrument is difficult (and target-dependent), and for that reason it is often fitted (this is the $\gamma$ parameter in \texttt{radvel}; \citealt{Fulton:2018a}). For a non-accelerating system (one with a constant RV), the unknown RV offset destroys any information an absolute RV measurement provides. However, if the RV zero-point is assumed to be the same for the planet and the star\footnote{Strictly speaking, this is not true, because stars have inherent RV offsets due to effects like convective blueshift and gravitational redshift \citealt{Chiavassa:2018a}; our field should be more careful about this as a rule.}, the RV \textit{difference} obviates the need to know or measure the RV zero point. 

In the case of a relative RV measurement, the model becomes:

\begin{equation}
    rv_p - rv_* = \sqrt{\frac{GM_{\rm tot}}{a (1-e^2)}}   (\cos (\omega_P+\nu)+e \cos \omega_P)\sin{i},
\end{equation} and the ability to constrain dynamical masses is lost. This is very often misunderstood; folks see ``RV'' and wonder why we can not get a planetary dynamical mass. 

In addition to their utility (or not) for measuring dynamical masses, radial velocity measurements can break eccentricity-inclination-semimajor axis degeneracies (see Section \ref{sec:ecc_inc}), and  $\Omega$/$\omega$ degeneracies (see Section \ref{sec:degeneracies_omegas}).

Because this review is focused on orbit-fitting for direct imaging, I do not further discuss measuring, calibrating, or interpreting RV measurements here, but I refer the interested reader to \cite{Lovis:2010a} for an excellent pedagogical introduction to the field.

\subsection{Absolute Astrometry}
\label{sec:data_absastrom}

Up to this point, I have only discussed \textit{relative} astrometry, which is a measurement of a secondary's position with respect to the primary. However, it is also possible to measure \textit{absolute} astrometry of individual stars by precisely tracking their sky positions relative to ``fixed'' background stars at large distances. Indeed, this is the measurement technique used by Gaia to detect exoplanets. Timeseries of absolute astrometry measurements enable orbit constraints. In the \texttt{orbitize!} coordinate system discussed in the previous Section, the absolute offset in stellar position due to orbital motion of a planet is:

\begin{equation}
\label{eq:radec_abs}
\begin{split}
    \Delta \mathrm{R.A.}_{*} = -\frac{M_p}{M_{\mathrm{tot}}} \varpi a (1 - e \cos{\mathrm{E}}) \left[ \cos{^2\frac{i}{2}} \sin{(\nu + \omega_{\mathrm{p}} + \Omega)} - \sin{^2\frac{i}{2}} \sin{(\nu + \omega_{\mathrm{p}} - \Omega)}) \right] \\
    \Delta \mathrm{decl.}_{*} = -\frac{M_p}{M_{\mathrm{tot}}} \varpi a (1 - e \cos{\mathrm{E}}) \left[ \cos{^2\frac{i}{2}} \cos{(\nu + \omega_{\mathrm{p}} + \Omega)} + \sin{^2\frac{i}{2}} \cos{(\nu + \omega_{\mathrm{p}} - \Omega)} \right]
\end{split}
\end{equation} which is equal to -$\frac{M_p}{M_{\mathrm{tot}}}$ multiplied by the relative astrometry measurements. As with the introduction of (absolute) RV measurements, adding absolute astrometry enables dynamical mass measurements of the planet when combined with relative astrometry measurements, motivating joint fits. (Alone, absolute astrometry constrains the quantity $M_p{M_{\mathrm{tot}}}^{-2/3}$, which can be seen by substituting Kepler's third law for $a$ in the Equation above.)

Again, because this review is focused on orbit-fitting for directly imaged companions, I do not further discuss details about collection or interpretation of absolute astrometric data here, but refer the reader to \cite{Brandt:2024a} for an overview.

\section{Posterior Sampling Algorithms}
\label{sec:fitting}

Posterior sampling is a fundamental problem in many Bayesian inference problems where the posterior (as in the case of orbit-fitting) cannot be calculated analytically. However, many algorithms struggle to both quickly and accurately sample posteriors for directly-imaged orbits because the posteriors are typically multi-modal (see e.g. Figures \ref{fig:orbit_frac_corner} and \ref{fig:ofti_oftEi}) and non-Gaussian (see e.g. Figures \ref{fig:ecc-inc-sma} and \ref{fig:omega-Omega}). Speeding up posterior computation typically focuses on two tasks: 1) speeding up the likelihood calculation, often by focusing on solving Kepler's equation, the most numerically intensive part of that calculation\footnote{\texttt{orbitize!} and \texttt{orvara} \citep{Brandt:2021b}, for example, implement Kepler's equation solvers in compiled languages, while \texttt{octofitter} \citep{Thompson:2023a} is entirely written in a compiled language.}, and 2) reducing the number of iterations (e.g. MCMC steps) needed through algorithmic means. 

Parallel tempered MCMC algorithms \citep{Earl:2005a} have been a major advantage in enabling sampling of multi-modal parameter spaces, and in particular parallel-tempered Affine-invariant samplers (\citealt{ForemanMackey:2013}, \citealt{Vousden_2015}) are excellent at sampling parameter spaces with highly covariant parameters; the backbone of both \texttt{orbitize!} and \texttt{orvara} is a parallel-tempered Affine-invariant MCMC algorithm, and many of the more complex posteriors sampled with \texttt{octofitter} use a parallel-tempered MCMC algorithm (see e.g. \citealt{Thompson:2025a}). More recently, the proliferation of numerical gradient calculators has enabled gradient-based algorithms like Hamiltonian Monte Carlo (HMC; see \cite{Betancourt:2017a} for a conceptual overview) to be implemented in orbit-fitting frameworks. HMC can dramatically decrease the number of iterations needed for convergence, but importantly, HMC algorithms cannot sample multi-modal posteriors.

Nested sampling algorithms (see \cite{Ashton:2022a} for a conceptual overview) are a less common choice as a primary posterior computation algorithm, often succumbing to low acceptance fractions as the fitters converge to the posterior, resulting in longer convergence times than MCMC algorithms. However, they are the algorithms of choice in certain toolkits (e.g. efit; \citealt{Meyer:2012a}). Some papers have also explored neural network based tools for posterior computation (e.g. \citealt{Sun:2022a}, \citealt{Liang:2026a}).

\subsection{OFTI and Analytic Linear Marginalization}

Another major way that orbit-fitting posterior computation algorithms reduce the number of iterations needed is by reducing the effective size of the parameter space through analytic marginalization over linear parameters (e.g. \citealt{PriceWhelan:2017a}, \citealt{Brandt:2021b}, \citealt{Ruffio:2019a}, \citealt{Kipping:2026a}). The Orbits for the Impatient (OFTI) algorithm \citep{Blunt:2017a} is closely related to linear marginalization, although we did not know it at the time the paper was published. The OFTI algorithm involves:

\begin{enumerate}
    \item drawing nonlinear orbital parameters $e$, $i$, $\omega_{\rm P}$, $\tau$, $\varpi$, M$_{\rm tot}$ from priors
    \item given nonlinear parameters, computing linear parameters $a$ and $\Omega$ such that $\rho_{\rm model}$(t$_{\rm ref}$) $\sim$ $\mathcal{N}(\rho_{\rm ref}, \sigma_{\rho_{\rm ref}})$ and PA$_{\rm model}$(t$_{\rm ref}$) $\sim$ $\mathcal{N}(\rm \theta_{\rm ref}, \sigma_{\rm \theta_{\rm ref}})$
    \item computing the likelihood and performing rejection-sampling to sample posteriors.
\end{enumerate}

where t$_{\rm ref}$ is the epoch of a chosen reference astrometric data point (generally the one with the smallest error), $\mathcal{N}(\rho_{\rm ref}, \sigma_{\rho_{\rm ref}})$ is a Gaussian probability density function with mean $\rho_{\rm ref}$ (the measurement of separation at t$_{\rm ref}$) and standard deviation $\sigma_{\rho_{\rm ref}}$ (the observational uncertainty on that measurement), $\theta_{\rm ref}$ is the position angle measurement at t$_{\rm ref}$, and $\sigma_{\rm \theta_{\rm ref}}$ is its observational uncertainty. In \cite{Blunt:2017a}, we demonstrated that OFTI was statistically valid (i.e. it produces random samples from the desired orbital posterior) empirically, by comparing the posteriors with those output from an independent MCMC implementation. We determined the effective priors OFTI was setting empirically as well. Below, I derive OFTI analytically (for the first time, as far as I know), taking the reader through the process of partial marginalization over linear parameters and uncovering slight differences between existing implementations of OFTI and the correct analytical procedure (which I hereby dub ``Orbits for the Extremely Impatient,'' or OFTeI) in the process.

\subsubsection{OFTeI: Marginalizing over Semimajor Axis and Position Angle of Nodes}
\label{sec:oftei}

Relative astrometry is often given in polar coordinates (separation from the host star, $\rho$, and position angle, $\theta$) rather than in Cartesian coordinates (Equation \ref{eq:radec})\footnote{One can make an argument that this is a ``better'' way to report relative astrometry for high-contrast imaging instruments, since systematic errors in these parameters are expected to be independent (i.e. plate scale and North angle are generally calibrated separately).}. In this measurement basis, Equation \ref{eq:radec} becomes:

\begin{equation}
\begin{split}
    \rho(t) =& \frac{1}{2}\varpi a (1-e\cos{\rm E(t)}) \sqrt{3 + \cos{2i} + 2\sin^2{i}\cos{2(\omega_{\rm P}+\nu(t))}}\\
    \theta(t) =& \, \Omega \, - \arctan{\frac{1}{\cos{i}\tan{\omega} + \nu(t)}},
\end{split}
\end{equation} where all variables are defined identically as in Section \ref{sec:bayesian}, and I have written out explicitly the time dependence of the anomalies (eccentric anomaly and true anomaly). We may notice that $\rho$ and $\theta$ are linear functions of $a$ and $\Omega$, or in other words that we can write:

\begin{equation}
\begin{split} \label{eq:f_and_g}
    \rho(t) &= a f(t)\\
    \theta(t) &= \Omega + g(t),
\end{split}
\end{equation} where $f(t)$ and $g(t)$ are nonlinear functions of time and other orbital parameters (excluding $a$ and $\Omega$). Let's now assume we have a dataset, consisting of $n$ separation measurements $\rho_i$, and $n$ corresponding position angle measurements $\theta_i$. The linearity of the relationship between $\rho$, $\theta$, $a$, and $\Omega$ allows us to write our model for $\rho_i$, $\theta_i$ as:

\begin{equation}
\label{eq:matrix}
    \begin{bmatrix}
    \rho_1 \\
    \vdots\\
    \rho_n\\
    \theta_1 - g_1\\
    \vdots\\
    \theta_n - g_n
    \end{bmatrix} = \begin{bmatrix} 
    f_1 & 0\\
    \vdots & \vdots\\
    f_n & 0\\
    0 & 1\\
    \vdots & \vdots\\
    0 & 1\\
    \end{bmatrix} \begin{bmatrix} a \\ \Omega \end{bmatrix},
\end{equation} For convenience, we will call the left-most matrix $y$, the left-middle matrix (also called the ``design matrix'') $X$, and the right-middle matrix $\beta$. We further assume that the data have Gaussian errors, or equivalently that:

\begin{equation}
    y - X \beta \sim \mathcal{N}(0, W),
\end{equation} where $W$ is the variance-covariance matrix:

\begin{equation}
W =
\begin{bmatrix}
    D_{\rho} & D_{c} \\
    D_{c} & D_{\theta}
\end{bmatrix},
\end{equation}

where

\begin{equation}
\begin{split}
D_{\rho} &= \mathrm{diag}\!\left(\sigma_{\rho_1}^2, \sigma_{\rho_2}^2, \ldots, \sigma_{\rho_{n}}^2\right) \\
D_{\theta} &= \mathrm{diag}\!\left(\sigma_{\theta_1}^2, \sigma_{\theta_2}^2, \ldots, \sigma_{\theta_{n}}^2\right)\\
D_{c} &= \mathrm{diag}\!\left(\mathrm{cov}(\rho_1,\theta_1), \mathrm{cov}(\rho_2,\theta_2), \ldots, \mathrm{cov}(\rho_{n},\theta_{n})\right),
\end{split}
\end{equation}  $\sigma_{\rho_i}$ is the observational uncertainty on the $i$th separation measurement, $\sigma_{\theta_i}$ is the $i$th observational uncertainty on the $i$th separation measurement, and cov$(\rho_i, \theta_i)$ is the covariance between the $i$th separation and position angle measurements.\footnote{Recall that covariance is correlation times the observational uncertainties of the two correlated measurements.} As in Section \ref{sec:bayesian}, we are implicitly assuming here that data points taken at different times are uncorrelated, but this assumption is not fundamental. 

As in Section \ref{sec:bayesian}, we can write down our full likelihood. For convenience, I'll rewrite Equation \ref{eq:likelihood} using matrices:

\begin{equation}
    p( y | \beta, \alpha) = \frac{1}{(2\pi)^{n} |W|^{\frac{1}{2}}} \exp\left[-\frac{1}{2}(y - X\beta)^T W^{-1}(y - X\beta)\right],
\end{equation} where $\alpha$ is the array of nonlinear model parameters (i.e. all of the orbital parameters excluding $a$ and $\Omega$). We want to integrate over the linear parameters in our model, $a$ and $\Omega$, in order to end up with a marginalized likelihood:

\begin{equation} \label{eq:gaussian_int}
    p(y| \alpha) = \int p(y|\beta,\alpha)p(\beta)d\beta.
\end{equation} We'll assume a Gaussian prior on $\beta$,\footnote{This is called the ``conjugate prior'' for a Gaussian likelihood because the marginalization, as we will see, is possible to do analytically.} with parameters precision matrix\footnote{A precision matrix is the inverse of a covariance matrix.} $A_{\rm pr}$ and mean $\beta_{\rm pr}$ chosen by the user, such that the prior is:

\begin{equation}
    p(\beta) =  \frac{|A_{\rm pr}|^{\frac{1}{2}}}{2\pi} \exp{\left[-\frac{1}{2}(\beta-\beta_{\rm pr})^TA_{\rm pr}(\beta-\beta_{\rm pr})\right]}.
\end{equation}

The integral in Eq \ref{eq:gaussian_int} is a standard Gaussian integral, which can be solved by completing the square\footnote{Bet you never thought you'd hear those words after pre-calc!} in the exponent and subsequently Googling one of several (fun and interesting) proofs. Our full marginalized likelihood (i.e. the solution to  \ref{eq:gaussian_int} is:

\begin{equation}  \label{eq:marg_like}
    \log{p(y| \alpha)} \propto -\frac{1}{2}\log|W| -\frac{1}{2}\chi^2_{\rm MAP} + \frac{1}{2}\log{2\pi |A|^{-1}},
\end{equation} where 

\begin{equation}
    A = X^TW^{-1}X + A_{\rm pr}
\end{equation} is the precision matrix of the conditional marginalized posterior over $a$ and $\Omega$, $p(\beta | \alpha, y)$, 

\begin{equation}
    \chi^2_{\rm MAP} = (y-X\hat{\beta})^T W^{-1}(y-X\hat{\beta})
\end{equation} is the $\chi^2$ of the maximum a posteriori (MAP) values of $\beta$, 

\begin{equation} \label{eq:beta_map}
\hat{\beta}=A^{-1}(X^TW^{-1}y + A_{\rm pr}\beta_{\rm pr})
\end{equation} is the vector of MAP values of the parameters $\beta$, and the conditional marginalized posterior over $a$ and $\Omega$ is:

\begin{equation} \label{eq:beta_cond_post}
    p(\beta | \alpha, y) = \mathcal{N}(\hat{\beta}, A^{-1}).
\end{equation}

We have now fully developed the math we need to sample from a partially analytically marginalized posterior. The full algorithm is:

\rule{0.95\textwidth}{1pt}

\textbf{Algorithm 1}: OFTeI Posterior Probability Computation

\rule{0.95\textwidth}{1pt}

\begin{enumerate}
    \item Generate samples for $e$, $i$, $\omega_{\rm P}$, $\tau$, $\varpi$, M$_{\rm tot}$.
    \item Compute MAP value of $a$ and $\Omega$ using Equation \ref{eq:beta_map}.
    \item Compute marginalized likelihood using Equation \ref{eq:marg_like}.
    \item Sample values of $a$ and $\Omega$ from their respective marginalized posterior (Equation \ref{eq:beta_cond_post}).
    \item Multiply marginalized likelihood (Equation \ref{eq:marg_like}) by desired prior probability on both nonlinear and linear parameters (keeping in mind that one prior on the linear parameters has already been set in Step 3, so the net prior will be the product of that prior and any prior set at this step).
\end{enumerate}
\rule{0.95\textwidth}{1pt} 

Note that the final step in the algorithm above allows us to set nonconjugate priors on linear parameters using a procedure analogous to importance reweighting, and the penultimate step allows us to sample from the linear parameters, aspects of this method I have not seen published elsewhere in the astronomy literature.

\subsubsection{OFTI}

Now that we have derived OFTeI, let us return to the empirical OFTI algorithm presented in \cite{Blunt:2017a}. How does it work, and does it give the same results as OFTeI?

The Orbits for the Impatient (OFTI) algorithm (partly based on an algorithm discussed in \citet{Konopacky:2016a}) represents a ``shortcut'' for drawing samples of semimajor axis and position angle of nodes from their conditional marginalized posterior (Equation \ref{eq:beta_cond_post}) for a \textit{single data point} (assuming no correlation between separation and position angle, discussed further below). I leave it as an exercise to the reader to prove that the scale-and-rotate step of the OFTI algorithm, as presented in \cite{Blunt:2017a}, is exactly equal to drawing a sample from Equation \ref{eq:beta_cond_post} for a single datapoint (again, assuming no data covariances). 

\begin{figure}
    \centering
    \includegraphics[width=0.5\linewidth]{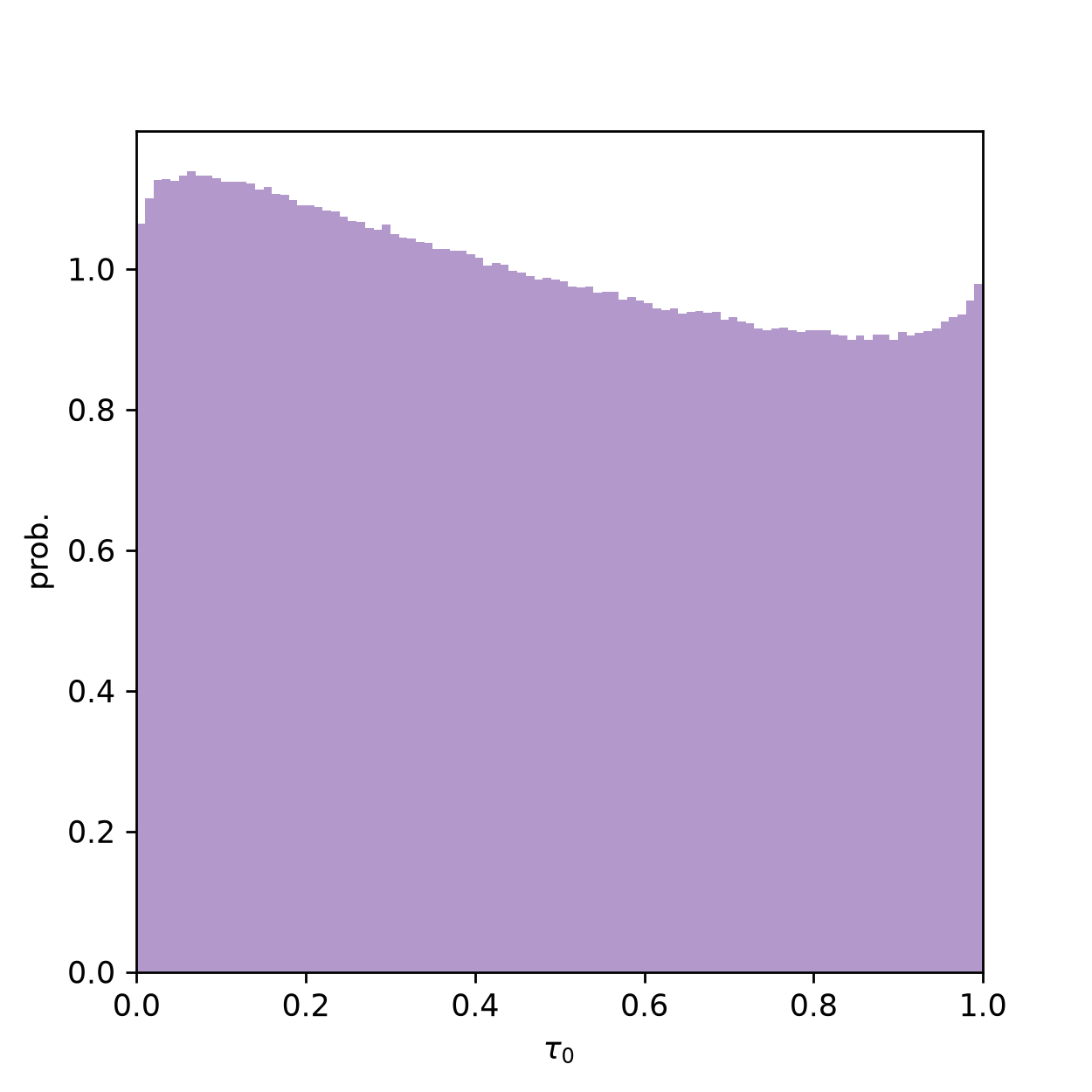}
    \caption{Effective prior on $\tau$ set by the default priors in \texttt{orbitize!} when using OFTI. Takeaway: OFTI, as implemented in \texttt{orbitize!}, sets a slightly nonuniform prior on $\tau$. }
    \label{fig:tau}
\end{figure}

Having proposed samples for the nonlinear parameters directly from the user-defined priors, and samples for the linear parameters using the scale-and-rotate ``hack'' for drawing samples from Equation \ref{eq:beta_cond_post}, OFTI next computes an approximately correct likelihood using a variation on Equation \ref{eq:marg_like}. There are three minor differences that I have noticed between OFTI and Equation \ref{eq:marg_like}:

\begin{enumerate}

\item In computing $\chi^2_{\rm MAP}$, OFTI uses the sampled values of $a$ and $\Omega$, not the conditional MAP values. In addition, OFTI draws samples from Equation \ref{eq:beta_cond_post} given a \textit{single} datapoint, whereas OFTeI computes the conditional MAP given \textit{all} datapoints. Note that these differences only affect the calculation of $\chi^2_{\rm MAP}$, not of the first or last terms.

\item In drawing random samples from Equation \ref{eq:beta_cond_post} for $a$ and $\Omega$, OFTI implicitly adds a gaussian probability term to Equation \ref{eq:marg_like}. In other words, OFTI adds a factor of:

\begin{equation}
    -\frac{1}{2}(\beta_{\rm sampled} - \hat{\beta}_{\rm one \,datapoint})^TA(\beta_{\rm sampled} - \hat{\beta}_{\rm one \,datapoint}) - \frac{1}{2}\log{2\pi}|A|^{-1}.
\end{equation} to Equation 20.

\item The last difference takes a little more explanation. In \cite{Blunt:2017a} paper, we glossed over an important aspect of the OFTI algorithm, which was nonetheless implemented in the original code\footnote{This did not stop others who independently implemented the algorithm (e.g. \citealt{Pearce:2019a}) from figuring this out anyway!}: OFTI holds mean anomaly of the scale-and-rotate epoch constant over the scale-and-rotate step. For \texttt{orbitize!}, we report in \cite{Blunt:2020a} that our default prior on $\tau$ is uniform between 0 and 1. In the case of our OFTI implementation, this is not quite true, because of this handling of mean anomaly. 

The scale-and-rotate step of OFTI, plus holding mean anomaly of the scale-and-rotate epoch constant, mean that $\tau$ values generated by the scale-and-rotate step of OFTI in \texttt{orbitize!} are given by:

\begin{equation}
    \tau = t_{\rm SAR}\left(\frac{1}{P_{\rm post}} - \frac{1}{P_{\rm pre}}\right) + \tau_{\rm pre}
\end{equation} where $t_{\rm SAR}$ is the time of the scale-and-rotate epoch, $P_{\rm post}$ is the value of orbital period after the scale-and-rotate process, $P_{\rm pre}$ is the value of orbital period before the scale-and-rotate process, and $\tau_{\rm pre}$ is the value of $\tau$ before the scale-and-rotate process. $P_{\rm pre}$, $P_{\rm post}$, and $\tau_{\rm pre}$ are all drawn from probability distributions: in \texttt{orbitize!}, assuming default priors, $\tau_{\rm pre}$ follows a uniform distribution, while the $P_{\rm pre}$ distribution is implicitly set by setting priors on M$_{\rm tot}$ and $a$ and computing $P_{\rm pre}$ with Kepler's third law, and the $P_{\rm post}$ distribution is set by the distribution of $a$ determined by the scale and rotate step (which in turn is affected by the priors on all the other orbital parameter priors except $\Omega$). Rather than calculating these effects from first principles\footnote{This is possible but would be very annoying.}, we can determine the effective prior set on $\tau$ in \texttt{orbitize!} using the default priors by simply plotting the distribution of $\tau$ after the scale-and-rotate step (Figure \ref{fig:tau}). Note that the IDL implementation of OFTI presented in \cite{Blunt:2017a} fits in T$_{\rm P}$, not $\tau$, and therefore sets a different effective prior.

Examining Figure \ref{fig:tau} reveals that the \texttt{orbitize!} default prior on $\tau$ is \textit{not} uniform, as claimed in \cite{Blunt:2020a}, but instead shows a slight preference for periastron passage to occur just after the reference epoch for $\tau$. 

\end{enumerate}

\begin{figure}
    \centering
    \includegraphics[width=\linewidth]{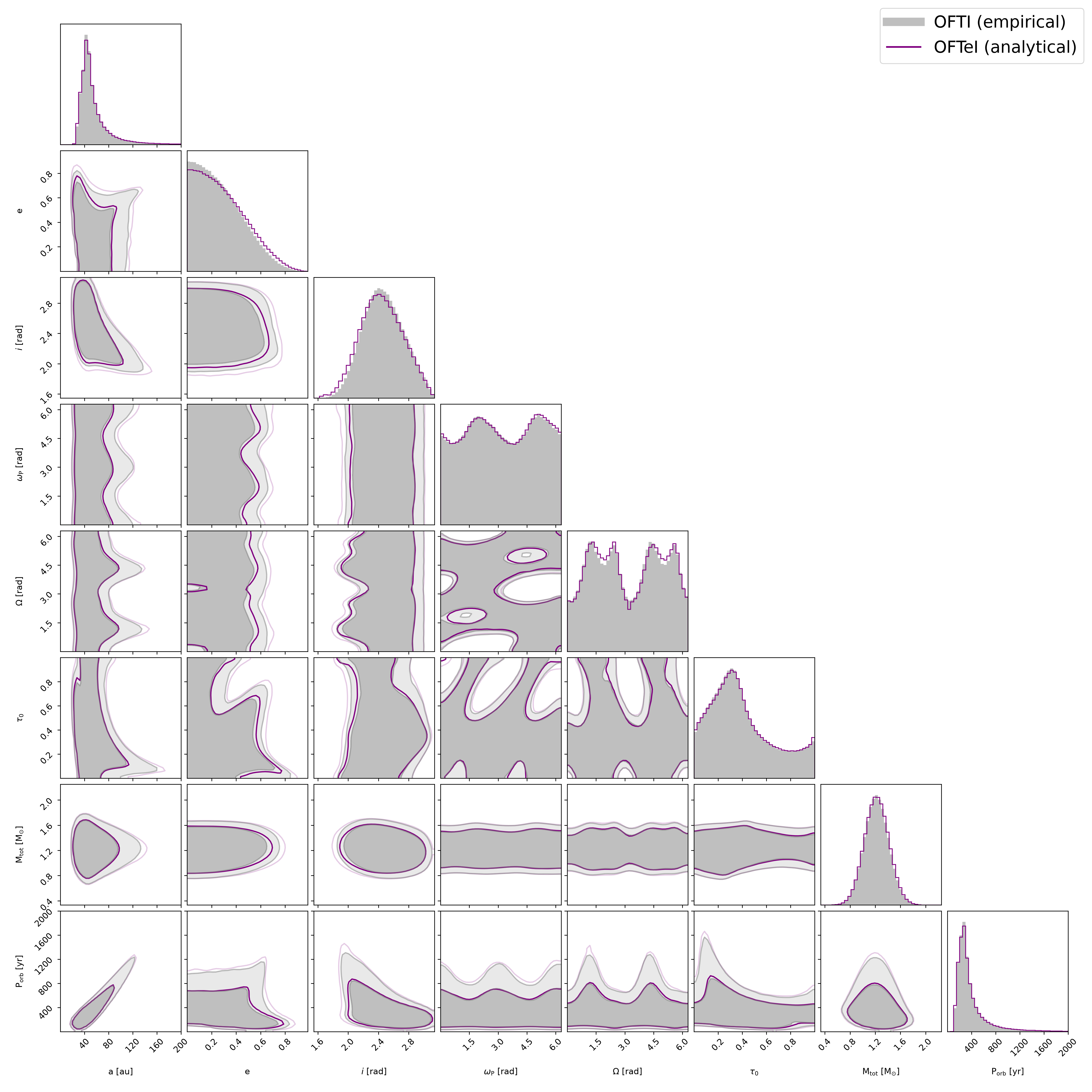}
    \caption{Comparison between posteriors produced for the GJ 504 b dataset presented in the \texttt{orbitize!} quickstart tutorial.\footnote{\href{https://github.com/sblunt/orbitize/blob/main/docs/tutorials/Quick-Start.ipynb}{https://github.com/sblunt/orbitize/blob/main/docs/tutorials/Quick-Start.ipynb}} Diagonal panels show marginalized one-dimensional posteriors, and off-diagonal panels show two-dimensional covariances between fitted parameters. Only 68\% and 95\% smoothed probability contours are shown. OFTI, as implemented in \texttt{orbitize!}, was run until 100,000 orbits were accepted using the default priors defined in \cite{Blunt:2020a}, applying a $\mathcal{N}$(1.22, 0.2) M$_{\odot}$ prior on M$_{\rm tot}$ and fixing parallax to be 56.95 mas. OFTeI was incorporated into an \texttt{emcee} sampling framework for this example; 1,000 walkers were run for 60,000 total steps, the first 10,000 of which were discarded as burn-in. OFTeI applied a log-uniform prior on semimajor axis bounded between 0.1 au and 500 au, default priors on $e$, $i$, $\omega_{\rm P}$, $\Omega$, and $\tau$, and a log-uniform prior on period bounded between (0.1$^3$ / 1.22)$^{1/2}$ years and (500$^3$ / 1.22)$^{1/2}$. Because OFTeI fits in a period/semimajor axis basis, while OFTI fits in a total mass/semimajor axis basis, OFTeI implicitly applies a different prior on total mass than OFTI. This was corrected in the OFTeI fit using a similar method to the one outlined in Appendix B of \cite{Blunt:2026a}; I calculated posterior probability for OFTeI by subtracting the ``effective'' prior probability imposed by the assumed priors on semimajor axis and period, then added the ``desired'' prior probability on total mass. Takeaway: OFTI and OFTeI produce very similar posterior estimates. The differences may be explained by the three items outlined in the text of this section.}
    \label{fig:ofti_oftEi}
\end{figure}

All three of these conspire to produce slight differences between OFTI and OFTeI (the latter is shown to be identical to MCMC sampling without linear marginalization over $a$ and $\Omega$ in the previous section). In \cite{Blunt:2017a}, we noticed one of these differences: OFTI appears to set a log-uniform prior on $a$. In Figure \ref{fig:ofti_oftEi}, we directly compare the outputs of OFTI and OFTeI.

As Figure \ref{fig:ofti_oftEi} shows, OFTI's ``mistakes'' do not make a noticeable impact on the recovered posteriors, at least for cases where OFTI has been used in the literature (i.e. for short orbital arcs). Beginning in \texttt{orbitize!} version 4, we implement OFTeI, rendering all of the above points moot, and deprecate OFTI (to be completely replaced with OFTeI+rejection sampling in a future version of the code).

\subsection{OFTeI-Gaia}

In this section, I outline how to apply the OFTeI algorithm (Section \ref{sec:oftei}) to absolute astrometry obtained by Gaia or Hipparcos (I'll say ``Gaia'' throughout the rest of this section, but this algorithm is equally applicable to Hipparcos data).

Gaia makes 1D measurements of stellar positions along a ``scanning angle,'' $\phi$, which changes as Gaia itself precesses in its orbit. Therefore, our two-body model for Gaia astrometry (analogous to Equation \ref{eq:radec}) is:

\begin{equation}
\varphi=\Delta \alpha_* \sin \phi+\Delta \delta \cos{\phi} + K,\\
\end{equation}
where 

\begin{equation}
\begin{split}
    \Delta \alpha_* &= \Delta \alpha_{0*}+\mu_{\alpha_*}\left(t-t_0 \right)+\varpi f_\alpha\\
    \Delta \delta &= \Delta \delta_0+\mu_\delta\left(t-t_0\right)+\varpi f_\delta\\
    K &= \varpi a_p(1-e \cos E) \left[  \cos \Omega\left(\cos \left(\nu+\omega_*\right) \cos \phi+\cos i \sin \left(\nu+\omega_*\right) \sin \phi\right)\right] + \left( \sin \Omega\left(\cos \left(\nu+\omega_*\right) \sin \phi-\cos i \sin \left(\nu+\omega_*\right) \cos \phi\right)\right],\\
\end{split}
\end{equation} $\varphi$ is our prediction for the abscissa (distance from the line with angle $\phi$ passing through the origin; in other words, a 1D measurement along the axis perpendicular to the Gaia scanning direction), $f_\alpha$ are parallax factors as defined by the Gaia team, $a_P$ is the semimajor axis of the photocenter (in au), $\mu_{\alpha_*}$ is the proper motion in right ascension, where the subscript indicates multiplication by $\cos{\delta}$, $\mu_{\delta}$ is the proper motion in declination, and $\Delta \alpha_{0*}$/$\Delta \delta_0$ are offsets from the catalog position. 

$K$ is the Keplerian component of our model, which depends on $a_p$. Defining $u$=$\varpi a_p \cos{\Omega}$ and $v$=$\varpi a_p \sin{\Omega}$, we may notice that there are seven linear parameters in this problem. Following Section \ref{sec:oftei}, we can define our model in linear matrix form as:

\begin{equation}
\label{eq:gaia_matrix}
    \begin{bmatrix}
    \varphi_1 \\
    \vdots\\
    \varphi_n\\
    \end{bmatrix} = \begin{bmatrix} 
    \sin{\phi_1} & (t_1 - t_0)\sin{\phi_1}  & \cos{\phi_1} & (t_1 - t_0)\cos{\phi_1} & f_{\alpha}\sin{\phi_1} + f_{\delta}\cos{\phi_1} & A_1 & B_1 \\
    \vdots & \vdots\\
     \sin{\phi_n} & (t_n - t_0)\sin{\phi_n}  & \cos{\phi_n} & (t_n - t_0)\cos{\phi_n} & f_{\alpha}\sin{\phi_n} + f_{\delta}\cos{\phi_n} & A_n & B_n\\
    \end{bmatrix} \begin{bmatrix} \Delta \alpha_{0, *} \\ \mu_{ \alpha_{*}} \\ \Delta \delta_{0} \\  \mu_{ \delta} \\ \varpi \\ u \\ v \end{bmatrix},
\end{equation} with covariance matrix given by:

\begin{equation}
    \Sigma = \mathrm{diag}\!\left(\sigma^2_{\varphi_1}, \sigma^2_{\varphi_2}, \ldots, \sigma^2_{\varphi_n}\right).
\end{equation}

Importantly, a$_p$ is the semimajor axis of the photocenter orbit around the barycenter, not the semimajor axis of the physical orbit of the star or planet. If the flux from the companion can safely be assumed to be negligible\footnote{For Gaia data alone, I recommend never making this assumption unless you have a very good reason.} (as in the case of a planet orbiting a star), then $a_p \propto M_{\rm p}/M_{\rm tot}^{2/3}$ (see Section \ref{sec:data_absastrom}). However, when the flux of the companion is not negligible, the flux ratio between the primary and the secondary must be taken into account when translating $a_p$ into constraints on dynamical masses. 

One complication with this formulation is that uniform priors on $u$ and $v$ do \textit{not} translate to uniform priors on $a_p$ and $\Omega$. If we assume improper uniform priors on $u$ and $v$ (i.e. uniform between -$\infty$ and $\infty$), we can calculate the effective prior on $a_p$ and $\Omega$ via the determinant of the Jacobian matrix of the coordinate transformation. Let our transformation be ($u$, $v$, $\varpi$) $\rightarrow$ ($a_p$, $\Omega$, $\varpi$), so the Jacobian of the transformation is given by:

\begin{equation}
    \text{J} = \begin{bmatrix}
        \varpi \cos{\Omega} & -\varpi a_p \sin{\Omega} & a_p \cos{\Omega} \\
        \varpi \sin{\Omega} & \varpi a_p \cos{\Omega} & a_p \sin{\Omega} \\
        0 & 0 & 1\\
    \end{bmatrix}
\end{equation} and its determinant is $|$J$|$ = $\varpi^2 a_p$. Therefore, the effective prior on $a_p$, $\Omega$, $\varpi$ set by the $u$, $v$ parametrization is:

\begin{equation}
    p(a_p, \Omega, \varpi) \propto \varpi^2 a_p
\end{equation} and ``undoing'' this prior amounts to applying an additional 1/($\varpi^2 a_p$) prior to MCMC samples in the $u$, $v$ basis. As an important note, this ``effective prior'' math only works when using an improper uniform prior on $u$ and $v$, and therefore will \textit{not} work for posterior sampling methods that require proper priors (like rejection sampling and nested sampling).



\section{Non-Keplerian Effects}
\label{sec:nonkepler}

When there are multiple planets orbiting the same primary star, we can observe deviations from ``pure'' Keplerian motion with precise enough instruments and under specific conditions. Detecting these deviations, as we will see, can actually break orbital degeneracies (Section \ref{sec:degeneracies}), providing otherwise unobtainable information about exoplanet orbits. Aside from being a rich source of information, non-Keplerian effects are also often (but not always) necessary to take into account in order to obtain correct orbital parameters given modern data (e.g. \citealt{Lacour:2021a}). 

In this section, I will go over two ``non-Keplerian'' approximations, spending much more time on the first for the simple reason that there is much less information available in the literature for this approximation.

\subsection{The Epicycle/Jacobi Approximation}
\label{sec:epicycle}

\begin{figure}
    \centering
    \includegraphics[width=\linewidth]{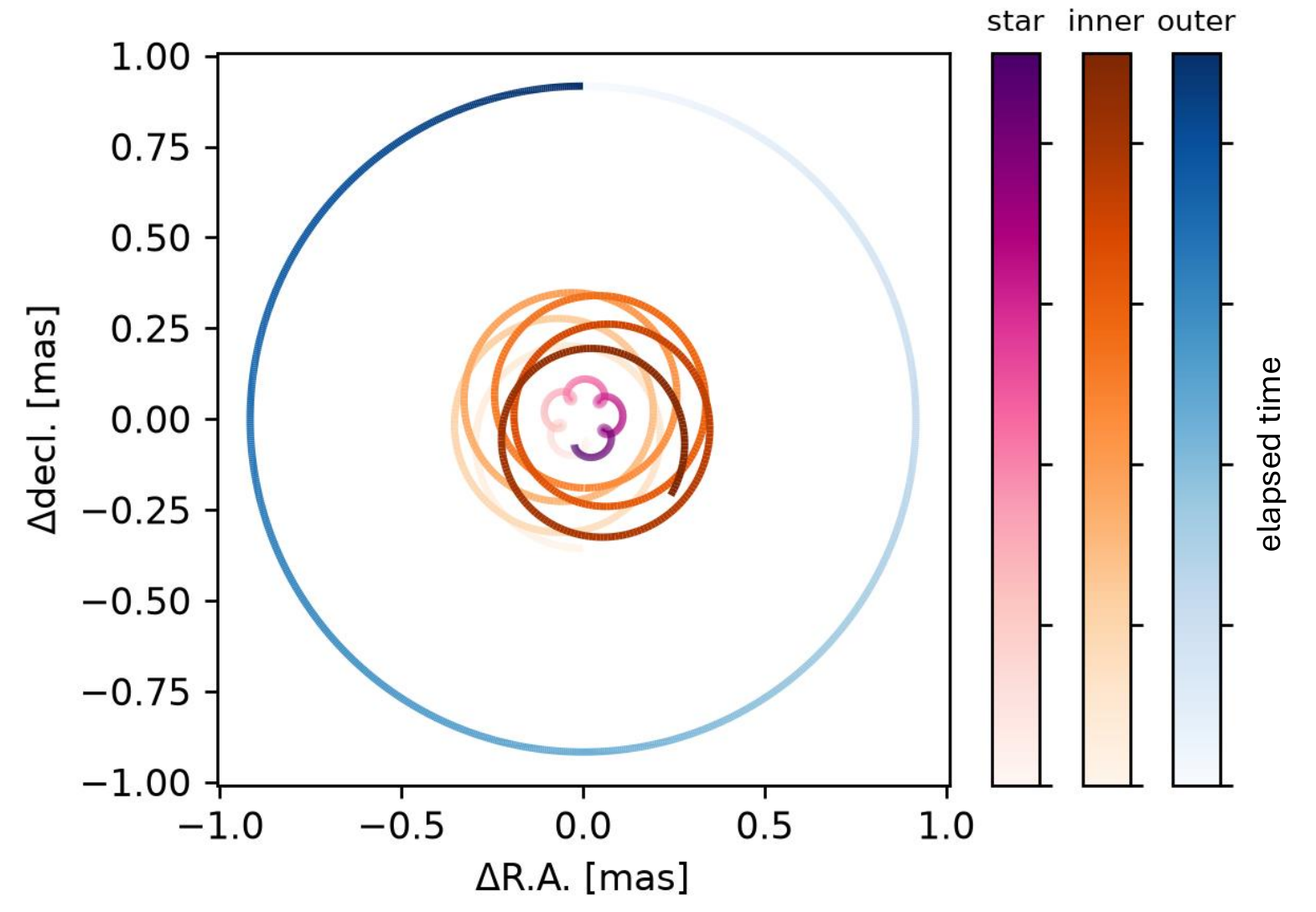}
    \caption{Sample orbital paths for a three-body system obeying the epicycle approximation to the N-body Hamiltonian. The system barycenter is at (0,0). Orbital tracks are color-coded by elapsed time, in arbitrary units. Takeaway: the outermost planet orbits the center of mass of the inner bodies in the system. The innermost planet orbits the central star, and the star's orbit appears epicyclic due to the orbits of all outer bodies.}
    \label{fig:epicycle}
\end{figure}

Following \cite{Wisdom:1991a} (see also \citealt{Beust:2003a}), we can write the Hamiltonian for the N-body problem (i.e. $n$ massive bodies interacting through Newtonian gravity alone) as:

\begin{equation} \label{eq:nbody_hamiltonian}
    H=\sum_{i=0}^{n-1} \frac{p_i^2}{2 m_i}-\sum_{i<j} \frac{G m_i m_j}{r_{i j}},
\end{equation} where $p_i$ is the momentum of body $i$, $m_i$ is its mass, and $r_{i j}$ is the distance between bodies $i$ and $j$. In order to simplify this problem\footnote{Analogous to how the two-body problem is simplified into a one-body problem using the reduced mass.}, \cite{Wisdom:1991a} rewrite this Hamiltonian using \textit{Jacobi coordinates} (e.g. \citealt{Plummer:1960a}), where the Jacobi coordinates are:

\begin{equation} \label{eq:jacobi}
    x_{i}^{'} = \begin{cases} 
      x_i - \frac{\sum\limits_{j=0}^{i-1}m_jx_j}{\sum\limits_{j=0}^{i-1}m_i}, & \text{if } i > 0 \\ 
      \frac{\sum\limits_{j=0}^{n}m_jx_j}{\sum\limits_{j=0}^{n}m_i}, & \text{if } i = 0 
   \end{cases}
\end{equation} where $x_{i}^{'}$ is the position of the $i$th planet in Jacobi coordinates and $x_i$ is the position of the planet in the standard (Cartesian) coordinate system. Scrutinizing Equation \ref{eq:jacobi} reveals that the Jacobi coordinates of bodies 1-n are the \textit{positions of the planets relative to the center of mass of all interior bodies,} and the Jacobi coordinate of body 0 (the primary star) is the center of mass of the system. In these coordinates, the Hamiltonian becomes:

\begin{equation}
\begin{aligned} H= & \sum_{i=1}^{n-1}\left(\frac{p_i^{\prime 2}}{2 m_i^{\prime}}-\frac{G m_i m_0}{r_i^{\prime}}\right) \\ & +\sum_{i=1}^{n-1}\left(\frac{G m_i m_0}{r_i^{\prime}}-\frac{G m_i m_0}{r_{i 0}}\right)-\sum_{0<i<j} \frac{G m_i m_j}{r_{i j}},\end{aligned}
\end{equation} where primes indicate Jacobi coordinates; the Jacobi coordinates for momenta are defined as $p_i^{'}=m_i^{'}v_{i}^{'}$, with $m_i^{\prime}=m_i\frac{\sum\limits_{j=0}^{i-1}m_i}{\sum\limits_{j=0}^{i}m_i}$, for $0<i<n$, $m_0^{\prime}=\sum\limits_{j=0}^{n-1}m_i$, and $r_i^{'} =||x_i^{'}||$. Let's define the left-most term as H$_A$, and the difference of the rightmost two terms to be H$_B$. Eagle-eyed observers (and/or students who recently took classical mechanics) may notice that H$_A$ is exactly a sum of Keplerian Hamiltonians, while H$_B$ does not depend on any momentum terms. Over short timescales in the case of a hierarchical system (i.e. $r_{01}<< r_{02} << ... << r_{0 \,n-1}$) with a massive central body, r$_i^{'}\approx r_{i0}$, which allows us to ignore the second term in the Hamiltonian, and gravitational interactions \textit{between planets} are negligible, allowing us to ignore the third term. This leaves us with a Hamiltonian described purely by H$_A$, or, in other words, a pure sum of Keplerians in Jacobi coordinates. An example plot of two planets orbiting a star with n-body motion following the epicycle approximation is shown in Figure \ref{fig:epicycle} 

When does this approximation break? On secular timescales (timescales much greater than the orbital periods of any objects in the system), H$_B$ can become non-negligible. In addition, close encounters between planets break the assumption allowing us to ignore the third Hamiltonian term, and non-hierarchical system architectures break the assumption allowing us to ignore the second term. 

A complication of applying this formalism for direct-imaging data is the fact that we measure relative astrometry: the separation between the $i$th planet and the star, not the separation between the $i$th planet and the center of mass of all interior bodies. Therefore, in order to write down a generative model to explain our data (analogous to writing down Equation \ref{eq:radec} for the approximate n-body case), we need to 1) calculate the predicted locations of all bodies in Jacobi coordinates, then 2) calculate the location of the star relative to the relevant interior barycenter, and add that offset to the Jacobi coordinate location. In equations: 

\begin{equation}
\label{eq:epicycle_predict}
\begin{split}
    \Delta \mathrm{RA}_i = \Delta \mathrm{RA}_{i}^{'} + \sum\limits_{0<j<i} \frac{m_j}{\sum\limits_{0\leq k \leq j}m_k} \Delta\mathrm{RA}_{j}^{'} \\
    \Delta \mathrm{decl}_i = \Delta \mathrm{decl}_{i}^{'} + \sum\limits_{0<j<i} \frac{m_j}{\sum\limits_{0\leq k\leq j}m_k} \Delta\mathrm{decl}_{j}^{'} \\
\end{split}
\end{equation} where $\mathrm{RA}_{i}^{'}$ is the x-component of x$_i^{'}$, and $\mathrm{decl}_{i}^{'}$ is the y-component. Practically, \texttt{orbitize!} implements this model by defining orbital semimajor axes in Jacobi coordinates (i.e. the semimajor axis of $\beta$ Pic b reported in \citealt{Lacour:2021a} is the semimajor axis of the orbit of planet b around the center of mass of the star and planet c)\footnote{This model is implemented in \texttt{orbitize!} \href{https://github.com/sblunt/orbitize/blob/af5c50bd8aac96768c4ba0a43416aac058f4d7b3/orbitize/system.py\#L463}{here} and \href{https://github.com/sblunt/orbitize/blob/af5c50bd8aac96768c4ba0a43416aac058f4d7b3/orbitize/system.py\#L545}{here}.}.

While you were confused by the notation, something magical happened: we wrote an equation for relative astrometry alone that depends on the (dynamical) masses of the inner planets in a directly-imaged system. This is powerful; with (sufficiently precise) astrometry alone, we can measure the masses of inner planets using the epicycle approximation. This has been done using ultra-precise astrometry from VLTI/GRAVITY (e.g. \citealt{Lacour:2021a}). 

\subsection{True N-body Motion}

In the above section, we ignored all but the first Keplerian term in the Hamiltonian, allowing us to approximate the N-body problem using a sum of Keplerians in Jacobi coordinates. As discussed above, this is not always sufficiently precise for the level of astrometric precision available. In particular, \cite{Covarrubias:2022a} showed that the epicycle approximation will break down for the HR 8799 planets given precise VLTI/GRAVITY astrometry with a five-year baseline. 

When the epicycle approximation breaks down, because planet-planet interactions become important, and/or the hierarchical assumption breaks down, the full N-body Hamiltonian (Equation \ref{eq:nbody_hamiltonian}) can be integrated over the timespan of the observations in order to produce a generative model. Such a backend solver is implemented in \texttt{orbitize!} using \texttt{rebound} \citep{2012A&A...537A.128R, REBOUND_21498578}. Orbit-fitting using true N-body models (i.e. not the epicycle approximation in the above section) has not made its way into the mainstream of direct-imaging orbit-fitting yet, but may rise in importance as more precise astrometric instruments come online and as astrometric baselines with existing precise instruments like VLTI/GRAVITY grow, and example applications in RV and absolute astrometric orbit-fits, particularly with close binaries, abound (e.g. \citealt{Huang:2025a}). Another extremely common application of N-body backends for orbit fits is for transit timing variations (TTVs; \citealt{Agol:2018a}).

\section{Second-order Effects}
\label{sec:secondorder}

In this section, I give a brief overview of several second-order effects that affect the orbits of directly-imaged planets. I focus on second-order effects relevant for relative astrometry, although for each of these the extension to absolute astrometry is straightforward. There are several second-order effects relevant for RV measurements (such as convective blueshift and gravitational redshift; see e.g. \citealt{Chiavassa:2018a}) that I ignore. 

\subsection{Perspective Effects}

\begin{figure}
    \centering
    \includegraphics[width=\linewidth]{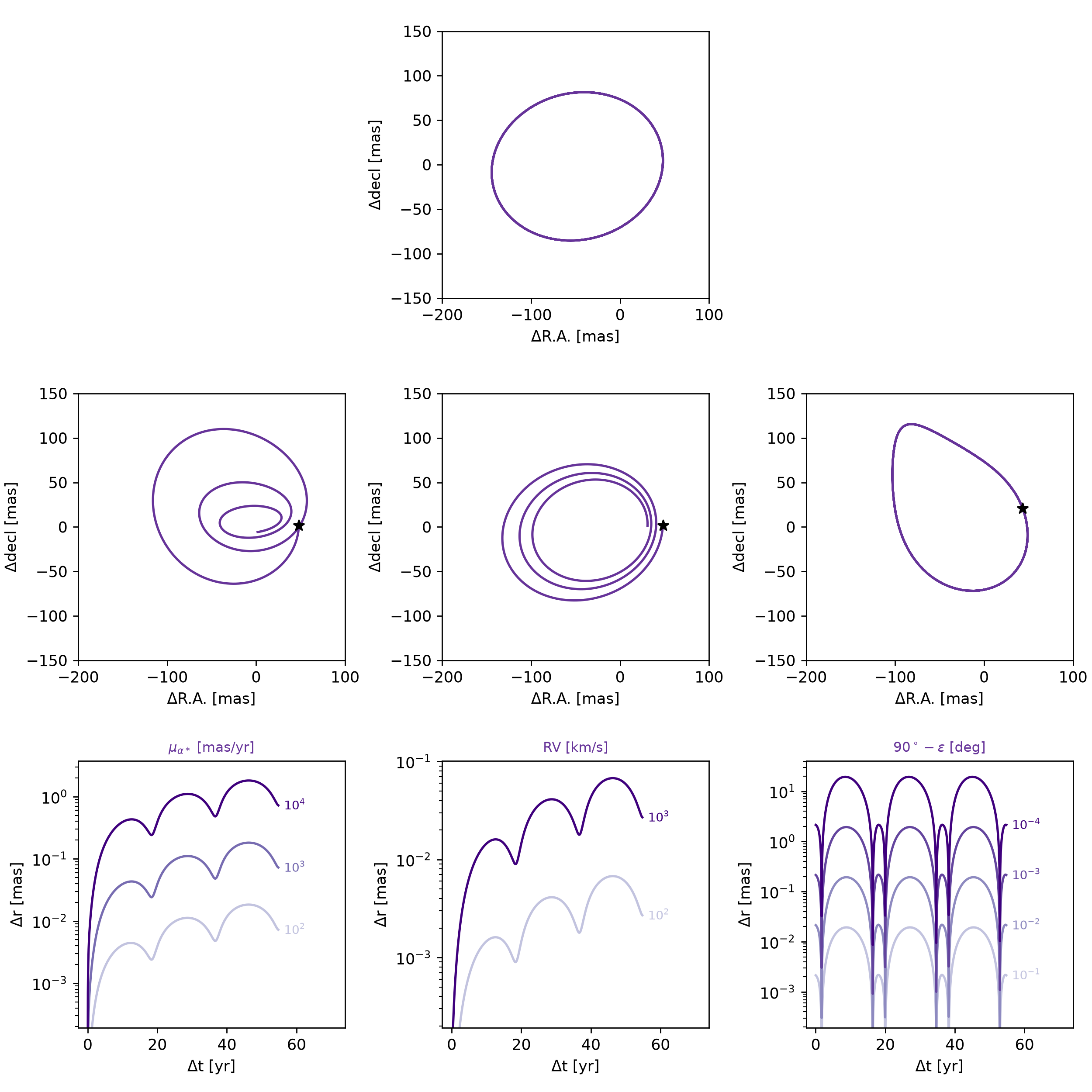}
    \caption{A collage of the impacts of various perspective effects on relative astrometric binaries. Top: unperturbed Keplerian orbit.  The orbital parameters used were: $a$=10 au, e=0.5, $\tau_0$=0, $i$=22.5$^{\circ}$, $\Omega$=45$^{\circ}$, $\omega_{\rm P}$=45$^{\circ}$, M$_1$ = 1 M$_{\odot}$, M$_2$ = 2 M$_{\odot}$, $\varpi$ = 10 mas. Middle left: apparent orbital motion for an exaggerated proper motion value of $\mu_{\alpha \cos{\delta}}=10^7$ mas/yr. As the planetary system moves relative to the observer, the orientation of the orbit appears to change. Bottom left: the scale of this effect over approximately three elapsed orbital periods for more realistic values of $\mu_{\alpha \cos{\delta}}$ (labeled next to each curve), quantified in separation from the orbital position expected for a system with zero proper motion. Middle: same as middle left, but for a system with an exaggerated systemic radial velocity of 10$^6$ km/s. As the planetary system moves away from the observer, the orbit appears to shrink. Bottom middle: same as bottom left, for more realistic values of systemic RV. Middle right: apparent orbital motion for a planetary system very close to a celestial pole (the barycenter of this system is located $10^{-4}$ $^\circ$ from the NCP). Because relative astrometry is measured in a tangent plane relative to the North celestial pole (NCP), an orbit at or near a celestial pole will appear distorted. In an extreme case, a planet orbiting a star located at the NCP will have a constant position angle, since position angle is measured relative to the NCP. Bottom right: same as bottom left, for barycenter locations $\epsilon$ $^\circ$ away from the NCP. Takeaway: perspective effects can subtly change the orbits of binaries that are fast-moving (which typically means nearby) or very close to the celestial poles.}
    \label{fig:perspective}
\end{figure}

\citet{Halbwachs:2009a} nicely summarize many aspects of the perspective problem, which are becoming more prevalent in the direct imaging literature (e.g. \citealt{Thompson:2025a}). In a nutshell, stars are moving in three-dimensional space, but we see their motions projected onto the celestial sphere. In general, we solve this problem by measuring a planet's offset from its primary star in a \textit{tangent plane} to the celestial sphere. However, this approximation begins to fail for stars with large proper motions or radial velocities, for very widely separated binary stars, and for stars very near the celestial poles. In Figure \ref{fig:perspective}, I visualize three specific failures of the tangent plane approximation. 

Although the manifestations of perspective effects are diverse, as Figure \ref{fig:perspective} shows, the correction is simple: for a given set of sky locations (measured in, e.g. the ICRS), parallax, radial velocity, and proper motion, convert to Cartesian coordinates and velocities, propagate (assuming linear space motion) to the current epoch, then convert back to sky location and calculate relative position. This process effectively models the impact perspective effects have on measurements taken using the tangent plane approximation. One consequence of this transformation is that orbital parameters are defined at a \textit{particular epoch}, since e.g. inclination depends on the observer's changing viewing angle. See \cite{Venner:2021a} for an example applying a similar procedure to correct for perspective effects in very widely-separated binaries.

\subsection{Light Travel Time Effects}

\begin{figure}
    \centering
    \includegraphics[width=\linewidth]{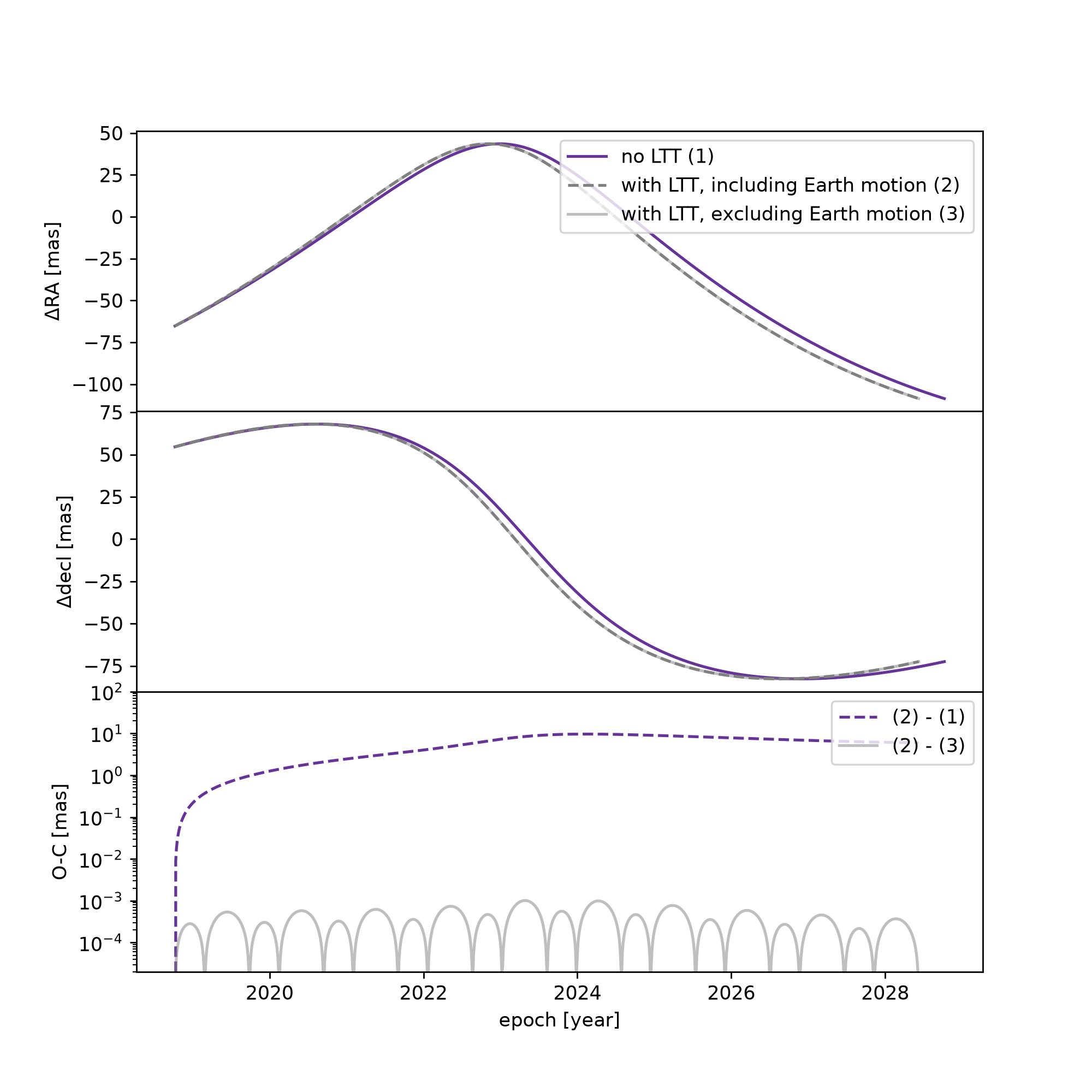}
    \caption{The effect of light travel time on an observed relative astrometric orbit. The starting orbital parameters used were: $a$=10 au, e=0.5, $\tau_0$=0, $i$=45$^{\circ}$, $\Omega$=45$^{\circ}$, $\omega_{\rm P}$=45$^{\circ}$, M$_1$ = 1 M$_{\odot}$, M$_2$ = 2 M$_{\odot}$, $\varpi$ = 10 mas. This system has an extreme RV of 10$^4$ km s$^{-1}$ (but zero proper motion) in order to demonstrate this effect. Top two panels: $\Delta$RA (top) and $\Delta$decl (middle) for a two-body Keplerian orbit. The purple solid curve (1) shows relative astrometry at times of observation, while the dashed gray line (2) shows relative astrometry at photon emission times. The dashed gray curve is the ``true'' orbital motion. The light gray solid curve (3) shows relative astrometry at photon emission times, \textit{excluding} the effect of the Earth's motion (the Rømer effect). Bottom panel: the differences between curves (2) and (1) and between curves (2) and (3). Takeaway: systems with large space motions relative to the solar system barycenter incur measurement timing errors due to light travel time. These errors increase with the baseline of observations.}
    \label{fig:ltt_visual}
\end{figure}

\begin{figure}
    \centering
    \includegraphics[width=0.5\linewidth]{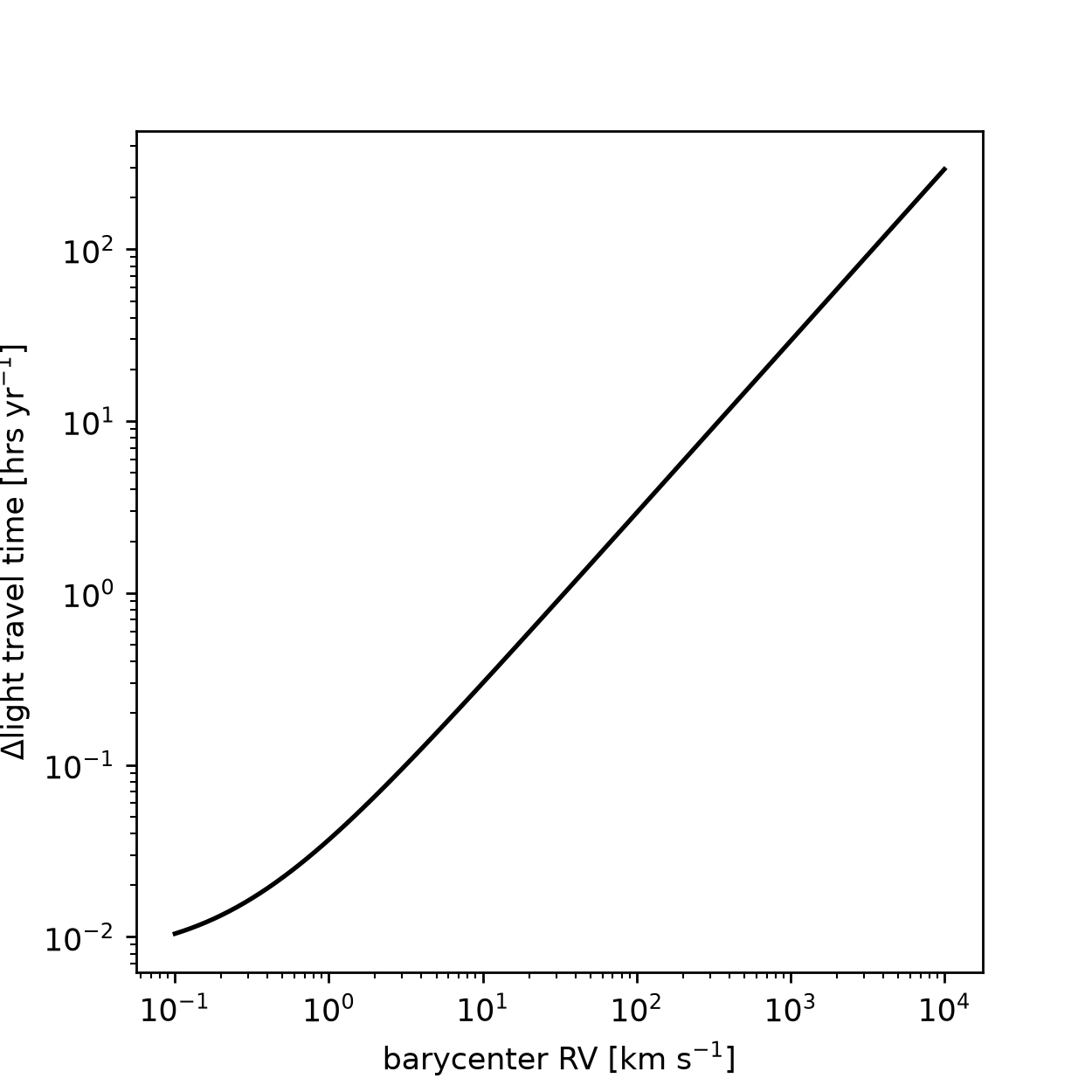}
    \caption{Change in light travel time as a function of barycenter RV. The orbital parameters used were the same as in Figure \ref{fig:ltt_visual}. Each point on this line represents the total change in light travel over approximately 10 years divided by the elapsed time. For example, a stellar system with a barycenter RV of 10 km s$^{-1}$ will accrue $\sim$ 0.2 hrs/yr of additional light travel time, meaning that a relative astrometric measurement observed 10 years after an initial measurement will need to have 2 hours of light travel time subtracted from its observation time. Takeaway: for stars with very large RVs relative to the Sun, changing light travel time can affect the times at which relative astrometric points are observed by up to hundreds of hours per year. For stars with average velocities, this effect is often negligible unless the observing baseline is very large.}
    \label{fig:ltt_magnitude}
\end{figure}

A planetary system with a high systemic radial velocity is moving away from our solar system over the observation baseline. Because of the finite speed of light, relative astrometric positions measured later will appear to ``lag'' their Keplerian expectations. See Figure \ref{fig:ltt_visual} for a visualization of this effect, and Figure \ref{fig:ltt_magnitude} for its magnitude. The finite speed of light is also important for very wide binaries; the finite depth of the orbit along the observer's line of sight means that photons from the primary were emitted at a different time than photons from the secondary, which can appear to ``break'' Keplerian dynamics if not modeled. 

The way to address light travel time effects is to model the changing light travel time along the observer's line of sight, ensuring that Keplerian predictions compared against the data are calculated at the \textit{observed} times, not photon emission times.  

\section{Conclusion}
\label{sec:concl}

\subsection{Summary}

In this paper, I have attempted to review the field of orbit-fitting for directly-imaged companions. In Section \ref{sec:intro}, I outlined many of the applications of orbit-fitting for direct imaging, including population-level eccentricity and obliquity modeling to understand planetary formation and evolution, the calculation of mutual inclinations in individual systems to understand the system's angular momentum distribution, studies of the interactions between planets and circumstellar dust, gas, and comets, dynamical mass measurements, location prediction for future observations, searches for unseen bodies in planetary systems (like other planets or moons), and understanding the long-term stability of planetary systems. In Section \ref{sec:bayesian}, I developed the standard Bayesian formalism for direct imaging orbit-fitting, also briefly discussing orbital parameter conventions and ``gotchas,'' as well as standard prior assumptions. In Section \ref{sec:degeneracies}, I discussed degeneracies and limitations of relative astrometry only orbits, focusing on the characteristic double-peaked distributions in $\Omega$ and $\omega_P$ and the banana-shaped eccentricity-inclination-semimajor axis degeneracy for incomplete orbits. In Section \ref{sec:data}, I extended the model of Section \ref{sec:bayesian} to cover joint fits with RVs and absolute astrometry, as well as which degeneracies are broken (and how) when combining datasets. In Section \ref{sec:fitting}, I briefly discussed posterior sampling algorithms, then went on a lengthy tangent to theoretically motivate the Orbits for the Impatient (OFTI) algorithm. In the process, I developed the Orbits for the extremely Impatient (OFTeI) algorithm, an analytic linear marginalization scheme that will be useful for relative astrometry as well as Gaia data. In Section \ref{sec:nonkepler}, I sketched the derivation of the hierarchical N-body problem, defining Jacobi coordinates and showing how the epicycle approximation can be used to constrain planetary dynamical masses. I also discussed ``true'' N-body motion, where interactions between companions cannot be ignored. Finally, in Section \ref{sec:secondorder}, I motivated and quantified two classes of second-order effects important for some planetary systems, particularly those that are nearby and fast-moving: perspective effects and light-travel-time effects. 

\subsection{Looking Ahead}

There are a number of exciting datasets on the near horizon for astrometry orbit-fitters: on the immediate horizon, Gaia's Data Release 4 (Dec 2026) is expected to deliver thousands of giant planet candidates via absolute astrometry taken over the first five years of the Gaia mission. For the first time, the Gaia epoch astrometry will also be available, allowing the community to perform its own orbit fits. Many of these targets will be independently detected with RVs and/or direct imaging, necessitating joint fits. In $\sim$2030, Gaia's Data Release 5 will make public the entire 10-year dataset, dramatically increasing the expected number of planet candidates \citep{Lammers:2026a}. 

The Roman Coronagraph Community Participation Program \citep{Wolff:2024a} will attempt to image giant planets in reflected light for the first time in early 2027, a feat which may also be possible with the Lazuli Extrasolar Coronagraph reflected starlight exoplanet campaign \citep{Pearce:2026a}, or even from the ground with VLTI/BIFROST \citep{Kraus:2022a}. The Chinese Space Station Telescope, equipped with the Cool Planet Imaging Coronagraph \citep{CSST:2026a}, is also scheduled for launch in 2027.

On slightly longer timescales, the direct imaging community is gearing up for high-contrast imaging with the upcoming proposed set of 30m class telescopes (TMT, GMT, and/or ELT; \citealt{Skidmore:2015a}, \citealt{Johns:2012a}, \citealt{Neichel:2018a}) and with the Habitable Worlds Observatory \citep{Astro2020}, all with the ultimate goal (among other complementary and equally important scientific objectives) of directly imaging Earth-like planets in the habitable zones of Sun-like stars in reflected visible light. Technology still stands in the way of this goal, and it is unclear as of yet whether the superior collecting area and diffraction-limited angular resolution of the ground-based telescopes or the location of HWO above the atmosphere will be sufficient to achieve the stability needed to achieve the necessary 10$^{-10}$ contrast.

Finally, there are several astrometry missions in active development. SHERA \citep{Bendek:2018a, Christiansen:2026a} is a NASA small explorer-class mission concept for searching for planets in the habitable zones of nearby multiple star systems. SHERA will rely on non-Keplerian deviations to the expected motion of the stellar multiples (Section \ref{sec:nonkepler}). In addition, the Closeby Habitable Exoplanet Survey (CHES; \citealt{Ji:2022a}) is a space-based project proposed by the Chinese Academy of Sciences. CHES is billed as a Gaia successor, using a similar absolute astrometric approach to search for exoplanets in the habitable zones of nearby stars.

Astrometric orbit-fitting has a bright future. The exciting suite of upcoming and proposed instruments and missions will ensure that the techniques and tools our field develops today will be used to understand nearby planetary systems in the decades to come.

\begin{acknowledgments}
Thank you first and foremost to Eric Nielsen, who drew the astrometric orbital elements on a whiteboard for me on the first day of my REU, and who has been a constant source of support and orbit-fitting wisdom in the 11 (!) years since then. 

Thanks to Ben Cassese, Clarissa Do Ó, Eshel Dror, Kyle Franson, David Kipping, Adrian Price-Whelan, Eric Nielsen, William Thompson, and Jason J. Wang for valuable discussion during the preparation of this manuscript.

I acknowledge the use of Claude for: 1) translating code for Show Me the Orbit (Fig \ref{fig:show-me}) from Python to HTML, 2) writing code to assist with aesthetic improvements of some figures in this manuscript, and 3) assistance performing some of the mathematical transformations presented in this manuscript. Whenever I used Claude to do math, I wrote an independent script to verify that the results were accurate. 

Some of the material in this paper has been adapted from otherwise unpublished parts of my PhD thesis. I am grateful to the 2024 Sagan Summer Workshop for inviting me to give a lecture about orbit-fitting for direct imaging that led to this paper. I gratefully acknowledge funding support from the NSF through the Astronomy \& Astrophysics Postdoctoral Fellowship Program, and from the Simons Foundation Scientific Software Research Faculty Award. 
\end{acknowledgments}

\vspace{5mm}

\software{This work made use of the following software packages: \texttt{astropy} \citep{astropy:2013,astropy:2018,astropy:2022,astropy_24340642}, \texttt{matplotlib} \citep{Hunter:2007}, \texttt{numpy} \citep{numpy}, \texttt{pandas} \citep{mckinney-proc-scipy-2010,pandas_23955360}, \texttt{python} \citep{python}, \texttt{scipy} \citep{2020SciPy-NMeth,scipy_22051554}, \texttt{astroquery} \citep{2019AJ....157...98G,astroquery_17163526}, \texttt{corner.py} \citep{corner-Foreman-Mackey-2016,corner.py_21208839}, \texttt{Cython} \citep{cython:2011}, \texttt{emcee} \citep{ForemanMackey:2013,emcee_10996751}, \texttt{h5py} \citep{collette_python_hdf5_2014,h5py_7560547}, \texttt{orbitize!} \citep{Blunt:2020a,Blunt:2024a, doo2026orbitizev4jointorbit}, and \texttt{ptemcee} \citep{Vousden_2015,ptemcee_23517315}. The following features of \texttt{orbitize!} were used: OFTI \citep{Blunt:2017a}. Software citation information aggregated using \texttt{\href{https://flatironinstitute.github.io/software-citation-station/}{The Software Citation Station}} \citep{software-citation-station-paper,software-citation-station-zenodo}.}

\bibliography{biblio}{}
\bibliographystyle{aasjournal}

\end{document}